\documentclass[prl,superscriptaddress,reprint,amsmath,amssymb,aps,longbibliography,floatfix]{revtex4-2}
\usepackage{graphicx}

\usepackage[
pdfstartview=FitH,
bookmarks=true,
breaklinks=true,
colorlinks=true,
linkcolor=blue,anchorcolor=blue,
citecolor=blue,filecolor=blue,
menucolor=blue,urlcolor=blue]{hyperref}

\usepackage{xcolor}
\usepackage[normalem]{ulem}
\usepackage{dsfont}

\newcommand{\ii}{\mathrm{i}}

\newcommand{\figureplaceholder}[1]{%
\fbox{%
\begin{minipage}[c][0.16\textheight][c]{0.94\linewidth}
\centering
\textbf{#1}\\[0.7em]
\small Figure artwork to be supplied.
\end{minipage}}}
\makeatletter
\let\auto@bib@innerbib\@empty
\makeatother

\begin{document}
\title{Fractal geometries of matter-wave interference in driven atomic collisions}
\author{Yuqi Liu}
\thanks{These authors contributed equally.}
\author{Tongkang Wang}
\thanks{These authors contributed equally.}
\affiliation{Quantum Science Center of Guangdong-Hong Kong-Macao Greater Bay Area, Shenzhen 518045, China}
\affiliation{Department of Physics and State Key Laboratory of Low Dimensional Quantum Physics, Tsinghua University, Beijing, 100084, China}
\author{Zeyuan Wang}
\author{Wenlan Chen}
\affiliation{Department of Physics and State Key Laboratory of Low Dimensional Quantum Physics, Tsinghua University, Beijing, 100084, China}
\author{Zhendong Zhang}
\affiliation{Department of Physics and Hong Kong Institute of Quantum Science and Technology, The University of Hong Kong, Hong Kong, China}
\author{Jiazhong Hu}
\affiliation{Quantum Science Center of Guangdong-Hong Kong-Macao Greater Bay Area, Shenzhen 518045, China}
\affiliation{Stellatomic Quantum Lab, Shenzhen 518045, China}

\begin{abstract}
Fractals organize physical phenomena across scales, yet in quantum systems, they usually arise from complex spatial structures, quasiperiodicity or criticality. 
Here, we show that simple sinusoidal modulation generates two distinct fractal geometries through quantum interference.
Periodic driving organizes interference zeros and Floquet resonances into a hierarchy with a box-counting dimension $3/2$, whose crossings form a nested fractal set of dimension $4/3$.
Using loss spectroscopy of a cesium Bose–Einstein condensate under an intensity-modulated laser or a modulated magnetic field, we experimentally map this fractal network and resolve the branch crossings.
Our results offer insights into the interplay of fractals with quantum interference, degeneracy, and topology in driven quantum matter.
They also provide a route to organizing interactions across scales and establish driven collisions as flexible testbeds for investigating non-Hermitian Floquet systems.
\end{abstract}
\maketitle

Fractal structures emerge in quantum systems across a diverse range of settings, including semiconductor billiards~\cite{Ketzmerick1996,Sachrajda1998,Crook2003}, fractal lattices~\cite{vanVeen2016,Kempkes2019,Xu2021}, quasiperiodic potentials~\cite{Tanese2014,Viebahn2019,Yao2019}, disordered models~\cite{Schreiber1991,Burmistrov2013,GarciaMata2017,Zhao2019}, and many-body systems~\cite{Mace2019,Lindinger2019}. 
They are commonly diagnosed through the scaling of eigenfunctions, energy spectra, or transport quantities, and the emergent characteristics are usually attributed to quantum interference, geometrical structure, or criticality.
Quantum carpets, or wave propagation under special initial conditions~\cite{Berry1996,Wojcik2000}, also exhibit fractal interference patterns, but typically in the space--time probability density.

Periodic driving offers an alternative route to fractality, as illustrated by several one-dimensional kicked models~\cite{Casati2000,Benenti2001,Carlo2005}. In some of these models, dynamical localization induces fractal fluctuations. A sinusoidally varying potential also allows dynamical localization at the zeros of the Bessel function~\cite{Dunlap1986,Lignier2007,Eckardt2017}. This localization is closely related to coherent destruction of tunneling (CDT) at the degenerate points of a simple periodically driven two-level system~\cite{PhysRevLett.67.516,PhysRevA.77.010101,IVAKHNENKO20231}. These degenerate points, which correspond to destructive interference, have also recently been found to exhibit conical intersections and carry a quantized topological charge~\cite{Kohler24,ChargePrior}. The natural question then is whether these points give rise to fractal structures.

\begin{figure*}[tp]
\centering
\includegraphics[width=\textwidth]{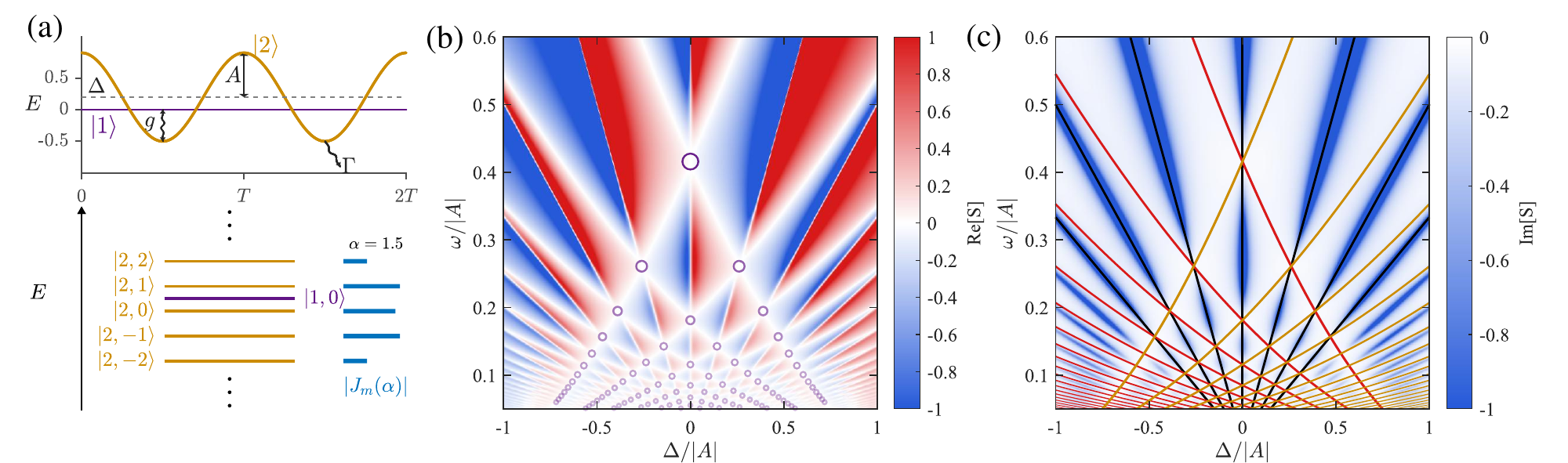}
\caption{\textbf{Fractal structures in the quasienergy spectrum of a driven two-level system.}
\textbf{(a)} Two-level system with coupling $g$, modulation $A\cos(\omega t)$ and decay rate $\Gamma$. This model can be regarded as a state coupled to a series of sidebands $|2,m\rangle $ labelled by $m\in\mathbb Z$, with strength $gJ_m(A/\omega)$.
\textbf{(b)} Real part of the dimensionless perturbative quasienergy $S$. The purple circles mark the crossing points of two Bessel zero families. They form a fractal set of box-counting dimension $4/3$.
\textbf{(c)} Imaginary part of $S$. The black lines represent the positions of resonances, the red lines represent the $J_{-\nu}(\alpha)=0$ family curves, and the yellow lines represent the $J_\nu(\alpha)=0$ family curves. They form a network of box-counting dimension $3/2$.}
\label{fig1}
\end{figure*}

Ultracold collisions make various interference phenomena accessible to experiment. In a condensate, modulating the scattering length can generate correlated harmonics of matter-wave jets~\cite{FengJets}, reverse pair emission~\cite{HuUnruh}, and select the symmetry of a density pattern~\cite{ZhangPatterns}. Near a Feshbach resonance, a pair of colliding atoms couples coherently to a molecular bound state~\cite{Inouye1998,Donley2002,Chin2010}. Through optical Raman coupling~\cite{Winkler2005,Wu2012,Jagannathan2016} or Floquet engineering~\cite{WangMWIT,Guthmann2026}, destructive interference via the dark state or the bound state in the continuum can suppress molecule formation and inelastic collisions. Feshbach resonances induced by an intensity-modulated laser~\cite{Wang2025} or a modulated magnetic field~\cite{Guthmann2025} are the collisional counterpart of driven two-level resonances. Similar interference effects at Bessel zeros or degenerate points are thus expected to be observed.

Here, we show that Bessel zeros and integer-order resonances form a network of box-counting dimension $3/2$, while the crossings between them form a fractal set of box-counting dimension $4/3$. These patterns first appear in the quasienergy spectrum of a driven two-level system, where the degenerate points, which have a nontrivial Floquet–Berry phase, also exhibit a $4/3$ fractal structure and, in the zero-coupling limit, coincide with the crossings between Bessel zeros and integer-order resonances. Subsequently, in a cesium Bose-Einstein condensate, we trace successive loss-suppression branches of Bessel zeros and resolve the pattern of their crossings by measuring the atoms remaining after a laser modulation pulse and a magnetic-field modulation pulse, respectively.



We start with two states $\lvert1\rangle$ and $\lvert2\rangle$ coupled with strength $g$. The second state is periodically shifted and has a decay rate $\Gamma$. In angular-frequency units,
\begin{equation}
\frac{H(t)}{\hbar}=
\left[\Delta+A\cos(\omega t)-\ii\frac{\Gamma}{2}\right]
\lvert2\rangle\langle2\rvert
+g\lvert1\rangle\langle2\rvert+g^*\lvert2\rangle\langle1\rvert.
\label{eq:Hamiltonian}
\end{equation}
Here, $\Delta$ is the static detuning, $A$ and $\omega$ are the modulation amplitude and frequency. This diagonal modulation yields the coupling term $gJ_m(A/\omega)$ between the $0$th and $m$th Floquet sidebands~\cite{Shirley1965,
Sambe1973}, as shown in Fig.~\ref{fig1}(a).

The interference features are identified in the perturbative Floquet quasienergy of the $g=0$ state $\lvert1\rangle$. Its second-order perturbative correction $\Sigma$, which is of order $|g|^2$ and governs the long-time decay behavior with $-2\mathrm{Im}\,\Sigma>0$~\cite{PhysRevResearch.5.023204}, is obtained by summing over all sidebands and is written in dimensionless form as
\begin{equation}
\begin{aligned}
\mathcal S(\widetilde\nu,\alpha)&\equiv\frac{\omega\Sigma}{|g|^2}=\sum_{m=-\infty}^{\infty}
\frac{J_m^2(\alpha)}{\widetilde\nu-m}\\
&=\frac{\pi J_{\widetilde\nu}(\alpha)J_{-\widetilde\nu}(\alpha)}
{\sin(\pi\widetilde\nu)},\qquad
\widetilde\nu=\frac{-\Delta+\ii\Gamma/2}{\omega},\quad
\alpha=\frac A\omega .
\end{aligned}
\label{eq:physical_response}
\end{equation}
The resummation follows from the Lerche--Newberger identity~\cite{Newberger1982,Newberger1983,BakkerTemme1984,PhysRevA.109.033702}, converting a coherent sum of integer-indexed pathways into Bessel functions of continuously varying order.

In the coherent limit of $\widetilde\nu\rightarrow\nu=-\Delta/\omega$, the numerator determines the destructive-interference conditions $J_\nu(\alpha)=0$ and $J_{-\nu}(\alpha)=0$, and the denominator generates a resonant condition $\nu\in\mathbb Z$. When $\Delta$ and $\omega$ are continuously varied, these conditions define an infinite set of intersecting curves in the parameter plane. As shown in Fig.~\ref{fig1}(b) and (c), the real and imaginary parts of the broadened response $\mathcal S$, expressed in terms of $\Delta/|A|$ and $\omega/|A|$, reveal how these curves and their crossings are distributed across the parameter plane. In addition, from Eq.~(\ref{eq:physical_response}), the response expressed in terms of $\Delta$ and $A$ satisfies the relations $\mathcal S(\Delta,-A)=\mathcal S(\Delta,A)$, $\mathcal S(-\Delta,-A)=-\mathcal S^*(\Delta,A)$, and $\mathcal S(-\Delta,A)=-\mathcal S^*(\Delta,A)$, the last of which is also visible in Fig.~\ref{fig1}(b) and (c).
These quasienergy properties are direct consequences of the $\mathbb{Z}_2\times\mathbb{Z}_2$ symmetry generated by half-period time translation and particle-hole symmetry~\cite{PhysRevB.93.075405} (see Supplementary Sec.~4). 
\begin{figure*}
\centering
\includegraphics[width=1\textwidth]{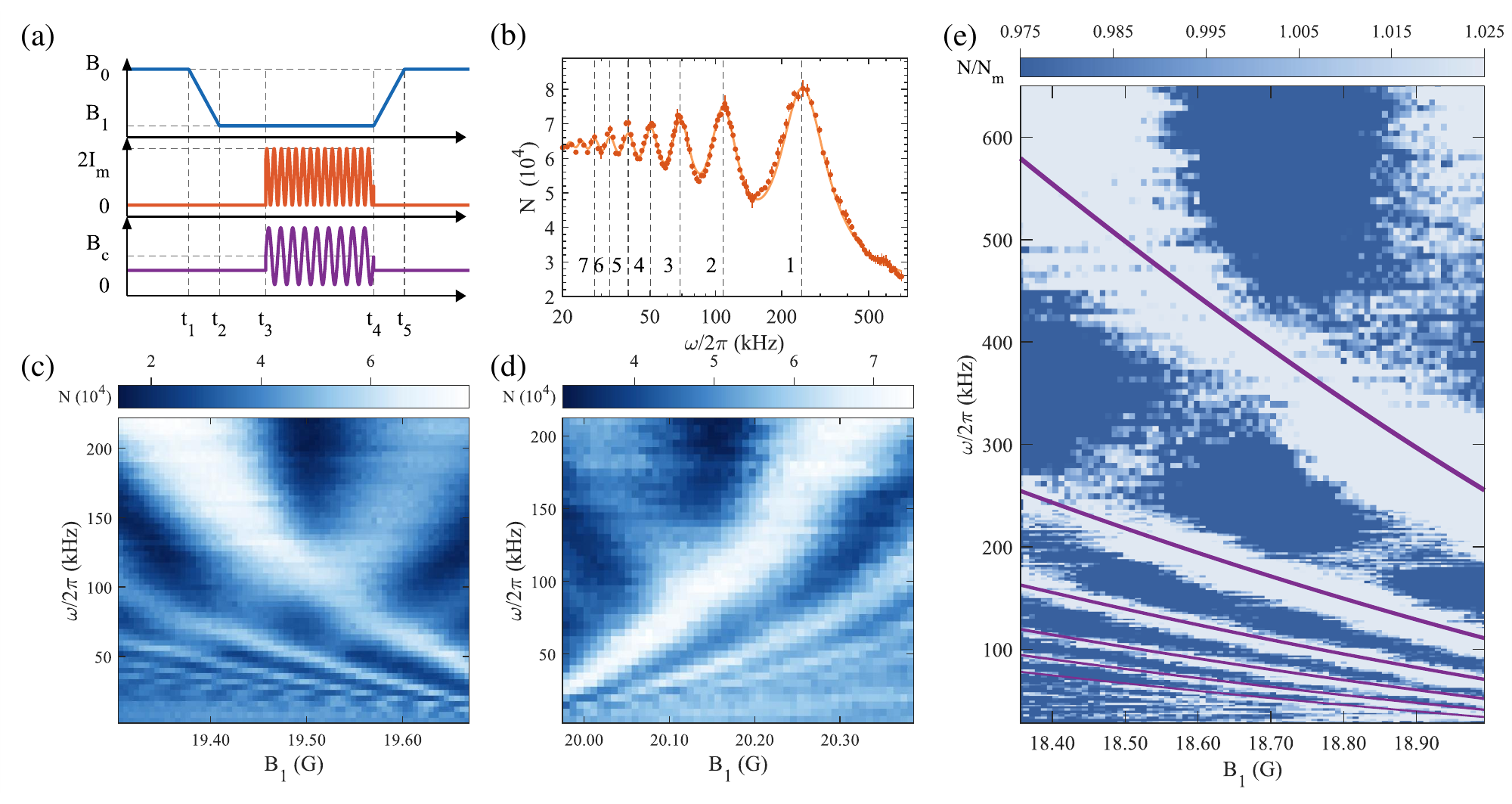}
\caption{\textbf{Experimental probe of the interference patterns.}
\textbf{(a)} Experimental sequence. After preparing a BEC at $B_0$, we ramp the bias magnetic field to the target value $B_{\mathrm{1}}$ and then switch on the intensity-modulated light or the modulated magnetic field to modulate the energy difference between the free-atom pair and the Feshbach molecular state. $B_1$ controls the static detuning. The remaining atoms after modulation are measured at $B_0$.
\textbf{(b)} Coherent destruction of resonance (CDR) under optical modulation at $\Delta=0$. The data are fitted with a solid curve using the atom-molecule interaction model presented in Supplementary Sec.~4. The grey dash lines mark the zeros of $J_0(\alpha)$. The modulation amplitude is $A/2\pi=+594.9\pm0.2~\mathrm{kHz}$.
\textbf{(c)}, \textbf{(d)} The measured two-dimensional loss spectrum in the $(B_{\mathrm{1}},\omega/2\pi)$ plane using intensity-modulated light with modulation amplitudes of $A/2\pi=+285.9\pm0.7~\mathrm{kHz}$ and $A/2\pi=-235.9\pm1.2~\mathrm{kHz}$, respectively.
\textbf{(e)} Two-dimensional map with each frequency row normalized by its median $N_{m}$ along the field axis. The color scale is $1\pm2.5\,\%$. Solid lines are the exact zeros of $J_{-\nu}(A/\omega)=0$ for $n=1,\dots,6$ branches, with $A/2\pi=+931.8\pm 2.2$~kHz.
}
\label{fig2}
\end{figure*}

\begin{figure}
\centering
\includegraphics[width=0.5\textwidth]{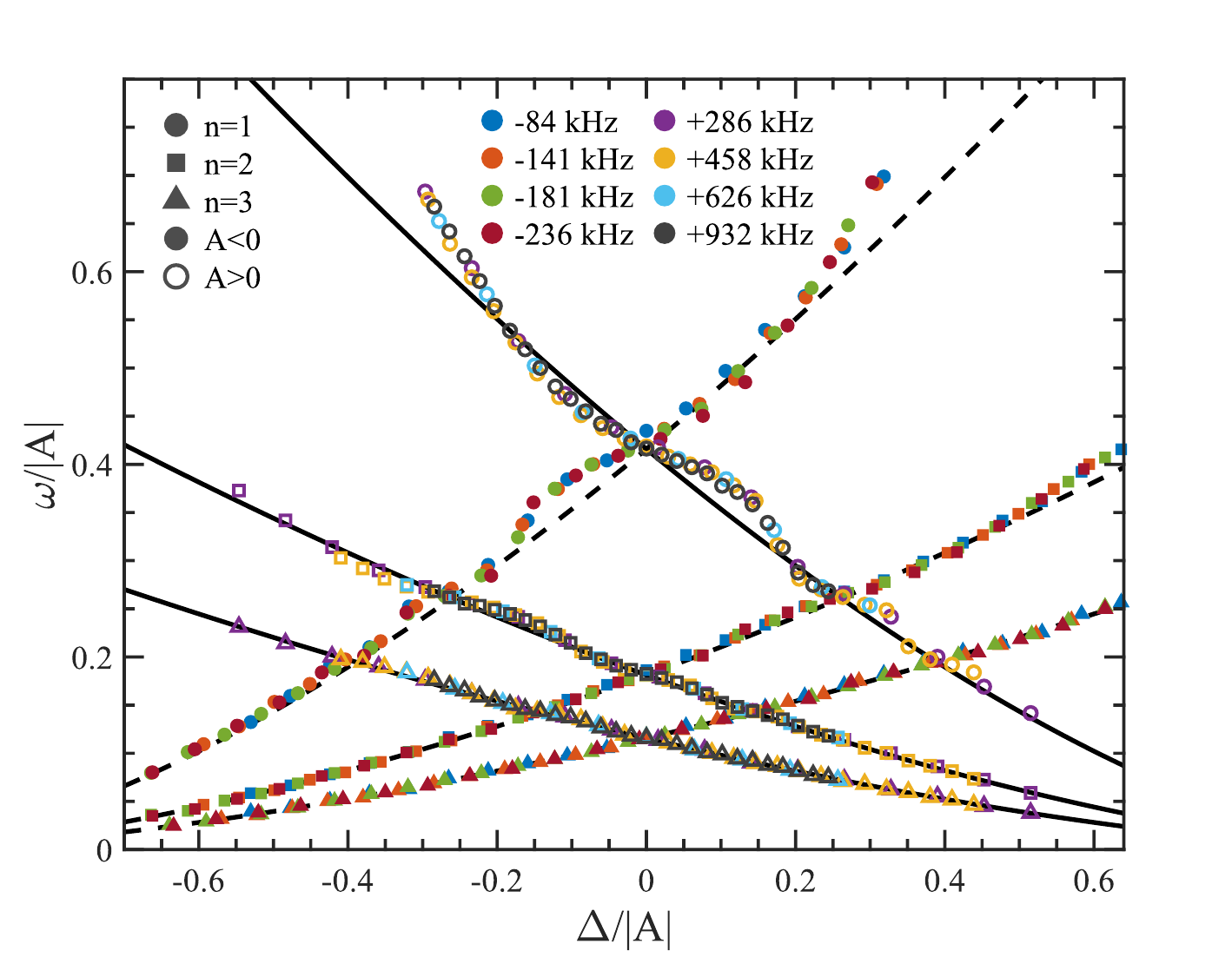}
\caption{\textbf{Scaling law across different modulation settings.}
Local maxima of the remaining atom number maps, extracted from the fitted loss response of eight scans for each modulation amplitude, plotted in the $(\Delta/|A|, \omega/|A|)$ plane (colors: $A/2\pi$ as listed in the legend; markers: branch index n = 1, 2, 3; filled (open) markers for $A < 0$ $(A >0)$, together with the exact zeros of $J_{-\nu}(\alpha) = 0$ (solid) and $J_{\nu}(\alpha)$ = 0 (dashed)). They collapse onto two common curve families.}
\label{fig3}
\end{figure}


To specify the fractal geometries, let $A>0$ (without loss of generality) and fix a nonzero-width detuning interval $I=[aA,bA]$ with $0<a<b<1$ (or equivalently $I = [-bA,-aA]$ for negative detuning) and a finite upper modulation frequency. Let $\mathcal K_I$ be the closure of the two Bessel zero families together with the integer-resonance families, and let $\mathcal C_I$ contain the crossings of the two zero families. Their box-counting dimensions are
\begin{equation}
\dim_{\mathrm B}\mathcal K_I=\frac32,
\qquad \dim_{\mathrm B}\mathcal C_I=\frac43.
\label{eq:dimensions}
\end{equation}
The dimension of box-counting measures how the number of equal-size boxes needed to cover a set grows as the size of the box tends to zero~\cite{Falconer2014}. Each of the three curve families also has a box-counting dimension of $3/2$.

In the sufficiently low-frequency range, the $n$th branch of either zero family approaches zero frequency as $\omega_n\propto(n-1/4)^{-1}$~\cite{Olver2010,Sher2023}. This $n^{-1}$ law leads to the box-counting dimension $3/2$. If $j_{m,k}$ is the $k$th positive zero of $J_m$, where $m,k$ are two integers, the crossings lie exactly on the integer resonances
\begin{equation}
(\Delta_{m,k},\omega_{m,k})=
\left(\frac{mA}{j_{m,k}}.\frac{A}{j_{m,k}}\right),\qquad k\geq1.
\label{eq:crossing_positions}
\end{equation}
Uniform bounds on the Bessel phase~\cite{Filonov2024} allow the crossings to be mapped to the rational grid $(k/m,1/m)$ with a box-dimension-preserving bi-Lipschitz map. The $4/3$ dimension is then verified through the established full-popcorn-set result~\cite{Chen2022}.
According to the perturbative treatment~\cite{ChargePrior}, each crossing is a conical intersection in the limit of $g\rightarrow0$ and gives a Floquet–Berry phase of $\pi$ for a Floquet state transported around it, thereby identifying its nontrivial $\mathbb Z_2$ charge.
These degenerated points shift away from the crossings along their resonance lines as $g$ varies and still form a set with box-counting dimension $4/3$.
Supplementary Secs.~2 and 3 give the proofs of all these covering laws.


We experimentally identify these zero curves and crossings in the inelastic loss of a modulated cesium BEC near a magnetic Feshbach resonance.
Our experimental sequence is presented in Fig.~\ref{fig2}(a). We prepare approximately $10^5$ atoms in the $|F=3,m_F=3\rangle$ state in a crossed dipole trap. Then we ramp the bias magnetic field from $B_0$ to $B_1$, wait for it to stabilize, and apply a pulse of intensity-modulated light or an oscillating magnetic field. The atomic pair state (corresponding to $\lvert1\rangle$) and the $4g(4)$ Feshbach molecular state~\cite{PhysRevA.87.032517} (corresponding to $\lvert2\rangle$) form a periodically modulated two-level matter-wave counterpart of the model in Eq.~(\ref{eq:Hamiltonian}), where the coupling to the $4g(4)$ state leads to trap loss. After the pulse, we switch off both the modulation and the trap, return the bias field to $B_0$, and measure the remaining atoms after free expansion. Integer resonance at $\Delta=m\omega$ greatly enhances the loss (i.e. modulation-induced Feshbach resonance~\cite{Wang2025}), while Bessel-zero curves correspond to the local loss minima. Specifically, loss dynamics can be described by a set of modulated mean-field equations, where the state $\lvert1\rangle$ is replaced by an atomic field and $\lvert2\rangle$ by a molecular field, as given in Supplementary Sec.~4. For light-intensity modulation, the AC Stark effect shifts and modulates the energy difference between the free-atom state and the molecular state with a sinusoidal function $A_{\rm dc} + A \cos(\omega t)$. The detuning $\Delta = \frac{\delta\mu}{\hbar}(B_1-B_{\rm res})+ A_{\rm dc}$, where $\delta\mu$ is the magnetic moment difference between $4g(4)$ and the free-atom state, $B_{\rm res}$ is the magnetic Feshbach resonance position of $4g(4)$, $A_{\rm dc}$ is the DC component of the modulated light shift. For magnetic modulation, the total magnetic field is $B_1+B_{\rm dc}+B_{\rm ac} \cos(\omega t)$, with static detuning $\Delta = \frac{\delta\mu}{\hbar}(B_1-B_{\rm res}+B_{\rm dc})$ and modulation amplitude $A=\frac{\delta\mu B_{\rm ac}}{\hbar}$. We tune the bias field $B_1$ to set the static detuning in both modulation methods.

Near zero static detuning, the large-amplitude modulation dresses the atom--molecule coupling by a factor $J_0(A/\omega)$ within the high-frequency approximation. At a zero of $J_0$, destructive interference suppresses the atom--molecule coupling and hence the Feshbach resonance loss. We term this suppression of the Feshbach resonance \emph{coherent destruction of resonance} (CDR), which is an analogue of CDT and shares the same interference mechanism~\cite{PhysRevLett.67.516,PhysRevA.77.010101,IVAKHNENKO20231}. In Fig.~\ref{fig2}(b), the local maxima in the measured remaining atom number versus modulation frequency coincide with the zeros of $J_0(A/\omega)$ (dashed lines), demonstrating CDR at an optical modulation amplitude of $A/2\pi=594.9\pm0.2$~kHz. The solid curves are fits to the data based on the dissipative atom--molecule mean-field dynamics for the experimental pulse duration (Supplementary Sec.~4).

We next measure the atom number on a two-dimensional map of the bias field and the modulation frequency. The optical modulation maps in Fig.~\ref{fig2}(c)-(e) resolve modulation-induced resonances at $\Delta=m\omega$ as enhanced loss. The ridges of high atom number trace the primary Bessel-zero branch and successive branches at lower frequencies, where the spacing between them decreases.
For a clearer display of the dense low-frequency branches, Fig.~\ref{fig2}(e) presents a map in which every frequency row is divided by its median over the magnetic field, so that deviations of a few percent become visible and the $n=1$ to $n=6$ branches are clearly resolved.

The loss asymmetries with respect to $\Delta=0$ in Fig.~\ref{fig2}(c)-(e) are unanticipated according to Eq.~(\ref{eq:physical_response}). In Fig.~\ref{fig2}(c) and (e), the contrast of the loss-suppressed branches at $J_{\nu}(\alpha)=0$ is much weaker than that at $J_{-\nu}(\alpha)=0$, whereas in Fig.~\ref{fig2}(d), the contrast of the loss-suppressed branches at $J_{-\nu}(\alpha)=0$ is much weaker than that at $J_{\nu}(\alpha)=0$. 
These asymmetries under optical modulation are attributed to a time-dependent decay rate, which arises because the applied light causes intensity-dependent dissipation via non-negligible bound-to-bound transitions from the $4g(4)$ ground molecular state to other excited molecular states~\cite{Bauer2009}. Intensity modulation then produces a periodic decay rate, $\Gamma(t)=\Gamma_{\rm dc}+\Gamma_{\rm ac}\cos\omega t$, where $\Gamma_{\rm dc}$ is the constant term and $\Gamma_{\rm ac}\cos\omega t$ the time-dependent term, which has the same phase as $|A|\cos\omega t$. In the corresponding two-level model, this time-dependent term breaks the half-period time-translation symmetry (the particle-hole symmetry is still preserved). Thus, the quasienergy spectrum is no longer symmetric with respect to $\Delta=0$. The resulting perturbative correction $\mathcal S(\widetilde{\nu},\alpha)$ in Eq.~\ref{eq:physical_response} is then modified by replacing $\alpha=\frac A\omega$ with $\widetilde{\alpha}=\alpha-i\frac{\Gamma_{ac}}{2\omega}$. The maps of the imaginary parts of the modified $\mathcal S$ and the mean-field loss response with time-dependent term, shown in Fig.~S3 of Supplementary Sec.~4, exhibit asymmetric behaviors similar to those in Fig.~\ref{fig2}, where the sign of $A$ determines which of the branches of $J_{-\nu}(\alpha)=0$ and $J_{\nu}(\alpha)=0$ has a much weaker loss-suppression response.

\begin{figure}[b]
\centering
\includegraphics[width=0.5\textwidth]{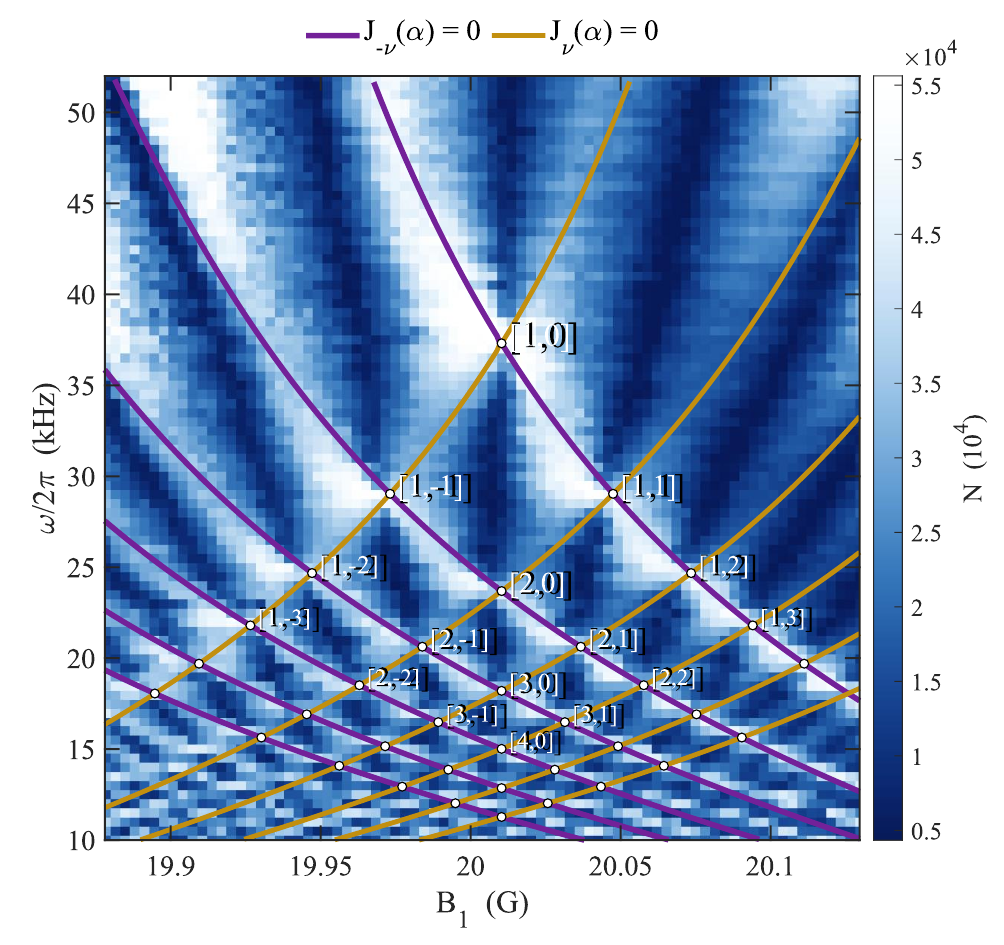}
\caption{\textbf{Interference zero families and their crossings under modulated magnetic field.}
Atom number versus $B_1$ and $\omega/2\pi$, with the the curves of $J_{-\nu}(\alpha)=0$ (purple) and $J_{\nu}(\alpha)=0$ (yellow), where the effective modulation amplitude $A(\omega)=A_{0}/\sqrt{1+(\omega/\omega_{c})^{2}}$, with $A_0/2\pi=267\mathrm{kHz}$, and $\omega_c/2\pi=13.3\mathrm{kHz}$.
The crossings occur are labeled as $[k,m]$, with $m$ the resonance order and $k$th zero $j_{m,k}$ of $J_{m}$.}
\label{fig4}
\end{figure}

Since the loss-suppression response branches on the detuning and modulation parameters through the ratios $\nu=-\Delta/\omega$ and $\alpha=A/\omega$, it is invariant under a common rescaling of $\Delta$, $\omega$, and $A$ (i.e., it obeys a scaling law). Transforming measurements into $(\Delta/|A|,\omega/|A|)$ tests the common Bessel-zero across different modulation settings. In Fig.~\ref{fig3}, the local peak positions of the remaining atom number, extracted from the fitted loss response for the different modulation settings, are plotted as $\omega/|A|$ against $\Delta/|A|$ on common axes. All peaks collapse onto two families of curves that are mirror images of one another about $\Delta=0$. The peak positions are therefore $A$-independent in these scaled coordinates and are labeled by the branch index $n$ and the sign of $A$. The $n^{-1}$ law can be tested through these extracted branches, as given in Supplementary Sec.~4.

Modulating the magnetic field avoids large time-dependent dissipation and additional excited-state decay, allowing the integer resonances, the loss-suppressed branches, and their intersections to be resolved simultaneously and clearly, as shown in Fig.~\ref{fig4}. However, frequency-dependent eddy currents cause the experimentally measured loss-suppressed branches to deviate from the ideal Bessel zero curves at a constant modulation amplitude. When the constant modulation amplitude is replaced by an effective modulation amplitude $A=A_0/\sqrt{1+(\omega/\omega_c)^2}$~\cite{477342,Podobedov2009}, where $A_0$ is the modulation amplitude in the absence of the eddy current and $\omega_c$ is the characteristic eddy-current frequency, the measured branches agree with the real Bessel zero curves (purple and yellow lines in Fig.~\ref{fig4}).

According to Eq.~(\ref{eq:crossing_positions}), the two Bessel zero families meet only on the resonance lines $\Delta=m\omega$. At such a point, $A/\omega$ coincides with the $k$th zero $j_{m,k}$ of $J_{m}$. We label the crossings in Fig.~\ref{fig4} as $[k,m]$, where $m$ denotes the resonance order and $k$ numbers the zeros along that resonance from high to low frequency. The crossings gradually become denser as the modulation frequency decreases, accumulating towards the boundary \(\omega \to 0\) and ultimately exhibiting a fractal structure. These structures are also expected in the interaction response under magnetic modulation, as discussed in Supplementary Sec.~6.

In conclusion, we have shown that simple sinusoidal modulation can generate two distinct fractal geometries through quantum interference. The loss-suppressed Bessel zeros and loss-enhanced integer resonances have box-counting dimension $3/2$, while their crossings form a fractal set of dimension $4/3$. Both are resolved in a driven cesium Bose--Einstein condensate, where the trap-loss map, rescaled by the modulation amplitude, falls onto the predicted curves and crossings over the accessible range of frequencies and amplitudes.

The degenerate points also form a $4/3$ fractal structure and coincide with the crossings in the weak-coupling limit. They are conical intersections and carry a Floquet–Berry phase of $\pi$ for a loop around each of them. Further experimental studies are expected by adiabatically changing the driving parameters around them and observing the geometric phase effect in driven atomic collisions~\cite{Kendrick2015,Valahu2023}. In addition, the effect of CDR at zero detuning crossings establishes large-amplitude modulation as a route to suppress the dissipation associated with the existing channel coupling, and this approach may be applied to molecular collision processes.

Periodic dissipation has previously been studied in parity-time symmetry-breaking transitions~\cite{Li2019,PhysRevResearch.5.023204}. Here, optical-intensity modulation introduces time-dependent dissipation that breaks the $\mathbb{Z}_2\times\mathbb{Z}_2$ symmetry. Purely real energy modulation can be realized using a laser with much larger detuning or magnetic-field modulation, where multi-frequency driving and phase control are both allowed. These flexibilities enable further investigation of various non-Hermitian Floquet systems in collisions by using different modulation waveforms, such as bichromatic drives with specific symmetry~\cite{PhysRevLett.110.016603} or commensurability~\cite{PhysRevB.92.245422}.

\clearpage
\onecolumngrid
\setcounter{equation}{0}
\renewcommand{\theequation}{S\arabic{equation}}
\setcounter{figure}{0}
\renewcommand{\thefigure}{S\arabic{figure}}
\renewcommand{\theHequation}{supp.\arabic{equation}}
\renewcommand{\theHfigure}{supp.\arabic{figure}}
\begin{center}
{\Large\bfseries Supplementary Information}\\[0.7em]
{\large Fractal structures of matter-wave interference in driven atomic collisions}
\end{center}

\section*{1. Experiment setup}

\textbf{\textit{Experimental sequence.}} A nearly pure condensate of $\approx10^{5}$ $^{133}$Cs atoms in $|F=3,m_F=3\rangle$ is prepared in a crossed dipole trap (1064~nm; vibrational frequencies $(22,23,56)$~Hz) at $20.43$~G. For measurements below $19.84$~G, the sample is first taken to $18.9$~G and held for 50~ms; the bias field is then ramped to $B_1$ in 0.3~ms and allowed to settle for 20~ms. The modulation is synchronized to the 50-Hz line; optical pulses last 4--5~ms and magnetic pulses 20~ms. After the modulation pulse, the trap is switched off, the field is returned to $20.43$~G, and the remaining atoms are imaged after 17.5~ms of free expansion.


\textbf{\textit{Modulation methods.}} Optical modulation is realized with an intensity-modulated laser beam propagating perpendicular to the quantization axis and linearly polarized along it ($351.4542$~THz for $A<0$ and $351.6104$~THz for $A>0$); the magnetic modulation is generated by a pair of series-connected Helmholtz coils. The detunings are those given in the main text. 

\section*{2. Interference zeros, resonances and the $3/2$ skeleton}
\label{sec:si_response}
\subsection*{Response function and geometric definitions}

In the conventions of Eq.~\eqref{eq:physical_response},
the dimensionless response is
\begin{equation}
\mathcal S(\widetilde\nu,\alpha)
=\sum_{m\in\mathbb Z}\frac{J_m^2(\alpha)}{\widetilde\nu-m}
=\frac{\pi J_{\widetilde\nu}(\alpha)J_{-\widetilde\nu}(\alpha)}
{\sin(\pi\widetilde\nu)}.
\label{eq:si_resummation}
\end{equation}
For constant $\gamma=\Gamma/2>0$, the imaginary part of $\mathcal S$ is
\begin{equation}
    \operatorname{Im}\mathcal S=-\omega\gamma\sum_{m\in\mathbb Z}
    \frac{J_m^2(A/\omega)}{(\Delta-m\omega)^2+\gamma^2}<0\qquad(\omega>0).
\end{equation}
The zeros of the real-order Bessel functions therefore do not become exact complex-response zeros at finite decay. All geometric theorems below refer to the ideal response for $\Gamma=0$. 



Without loss of generality, let $A>0$, $I=[aA,bA]$ with $0<a<b<1$ (the endpoints are outside the uniform estimates; the branch law at $\Delta= 0$ follows by taking $a\rightarrow0$), and an upper frequency $\omega_0>0$. Define, in $I\times(0,\omega_0]$,
\begin{align}
\mathcal Z_\pm&=\{(\Delta,\omega):J_{\mp\Delta/\omega}(A/\omega)=0\},\\
\mathcal P&=\{(\Delta,\omega):\Delta/\omega\in\mathbb N\},\qquad
\mathcal K_I=\overline{\mathcal Z_+\cup\mathcal Z_-\cup\mathcal P},\\
\mathcal C_I&=\mathcal Z_+\cap\mathcal Z_-.
\label{eq:si_sets}
\end{align}
The closure is taken in $I\times[0,\omega_0]$. $\mathcal P$ includes resonance points where the residue is zero. A finite change of upper cutoff does not affect the dimensions proved below.

For a bounded set $E$, let $N_\epsilon(E)$ be the least number of closed squares of side $\epsilon$ covering it. Its lower and upper box dimensions are the liminf and limsup of $\log N_\epsilon(E)/\log(1/\epsilon)$. When these agree, their common value is $\dim_{\mathrm B}E$. Fixed nonsingular coordinate rescalings, and more generally bi-Lipschitz maps, preserve box dimension; taking closure also preserves it~\cite{Falconer2014}. We therefore work with the scaled coordinates $r=\Delta/A$ and $w=\omega/A$ below, and the Bessel order of the two zero families is $\nu=-\Delta/\omega=-r/w$. 

\subsection*{Proof of the skeleton dimension 3/2}
\label{sec:si_skeleton}

\noindent\textbf{Uniform branch lemma.}
For either Bessel zero family, all sufficiently low-frequency branches are graphs on $[a,b]$ of the form
\begin{equation}
w_n^\pm(r)=\frac{\Psi_\pm(r)}{\pi(n-1/4)}+R_n^\pm(r),
\qquad \|R_n^\pm\|_{C^1([a,b])}\leq C n^{-3},
\label{eq:si_branch}
\end{equation}
where
\begin{equation}
\Psi_+(r)=\sqrt{1-r^2}-r\arccos r,
\qquad \Psi_-(r)=\Psi_+(r)+\pi r.
\label{eq:si_actions}
\end{equation}
The integer $n$ labels consecutive sufficiently large phase levels; a finite shift in this label is immaterial.

\emph{Proof.}
Write $J_\nu(x)+\ii Y_\nu(x)=M_\nu(x)\exp[\ii\chi_\nu(x)]$, where $M_\nu>0$ and the continuous phase is fixed by $\chi_\nu(0+)=-\pi/2$. In the region $r\in[a,b]$, $w\to0^+$, the differentiable uniform Debye expansion gives
\begin{equation}
\chi_{r/w}(1/w)=\frac{\Psi_+(r)}w-\frac\pi4+\eta(r,w),
\qquad |\eta|+|\partial_r\eta|+|w\partial_w\eta|\leq Cw.
\label{eq:si_phase_symbol}
\end{equation}
The compact restriction away from $r=0,1$ is essential. Termwise
differentiation in argument and order is justified by the joint phase expansions of Sher~\cite{Sher2023}; see also the Debye expansions in Ref.~\cite{Olver2010}. Thus the remainder estimate includes the derivatives needed here, not just a pointwise error.

\begin{figure}[b]
    \centering
    \includegraphics[width=1\linewidth]{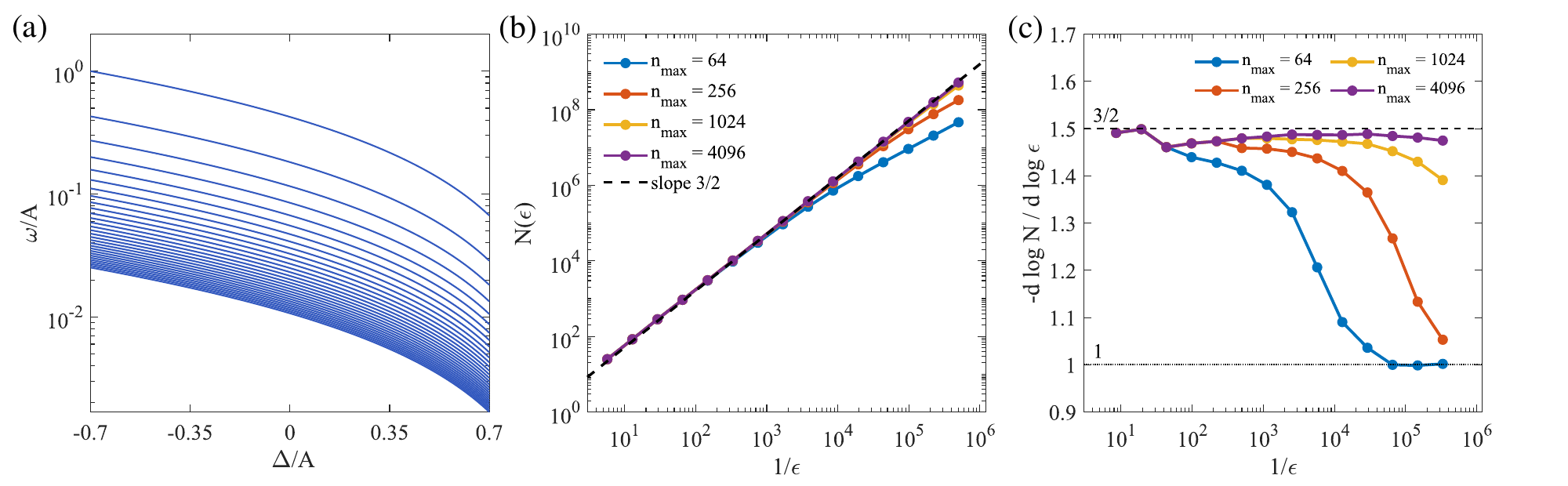}
    \caption{\textbf{Box count of the interference-zero skeleton.} \textbf{(a)} Branches $w^-_n(r)=\Psi^-(r)/[\pi(n-1/4)]$ of Eq.~\eqref{eq:si_branch}, $n=1,\dots,30$, in the scaling coordinates $\Delta/A$, $\omega/A$ over $\Delta/A\in[-0.7,0.7]$, and the $\omega/A$ axis is logarithmic. \textbf{(b)} Number $N(\epsilon)$ of $\epsilon$-squares intersecting the union of the branches, versus $1/\epsilon$, for $n_{\max}=64$, 256, 1024 and 4096 branches. \textbf{(c)} Running exponent $-\mathrm{d}\log N/\mathrm{d}\log\epsilon$ obtained from the same data, on the same abscissa. The box size ranges from $1.75\times10^{-1}$ down to $2\times10^{-6}$. When the retained branches are too few to resolve the fractal structure, the exponent falls rapidly towards $1$. The smaller $n_{\max}$, the earlier this happens. In \textbf{(b)} and \textbf{(c)} the black dashed line is the $\epsilon^{-3/2}$ power law, and the dotted line marks the value 1 in \textbf{(c)}.}
    \label{fig:dim 1.5}
\end{figure}

The Bessel connection formula implies the exact identities
\begin{equation}
J_\nu(x)=M_\nu(x)\cos\chi_\nu(x),\qquad
J_{-\nu}(x)=M_\nu(x)\cos[\chi_\nu(x)+\pi\nu].
\end{equation}
Their zeros therefore satisfy $\Psi_\pm(r)/w-\pi/4+\eta(r,w)=\pi(n-1/2)$. Since $\Psi_\pm$ are bounded away from zero on $[a,b]$, the derivative with respect to $w$ is $-\Psi_\pm/w^2+O(1)$ and is nonzero for small $w$.
The implicit function theorem yields one graph for each sufficiently large $n$. Solving the equation with the bounds in Eq.~\eqref{eq:si_phase_symbol} gives Eq.~\eqref{eq:si_branch}, including its $C^1$ remainder. \hfill$\square$

In particular, uniformly on $[a,b]$,
\begin{equation}
c_1n^{-1}\leq w_n^\pm\leq c_2n^{-1},\qquad
c_3n^{-2}\leq w_n^\pm-w_{n+1}^\pm\leq c_4n^{-2},
\qquad |\partial_rw_n^\pm|\leq C/n.
\label{eq:si_spacing}
\end{equation}
The resonance curves $w_m^{\mathrm p}(r)=r/m$ satisfy the same bounds. Here and below, constants may depend on $a,b$ and the fixed upper cutoff, but not on the branch index or covering resolution.

\noindent\textbf{Theorem S1.}
The closure of each of the three curve families, and their finite union $\mathcal K_I$, has box dimension $3/2$.

\emph{Proof.}
For an upper bound, split a family at $N=\lceil\epsilon^{-1/2}\rceil$. Each of the first $N$ graphs has uniformly bounded length and can be covered by $C\epsilon^{-1}$ squares. The remaining graphs lie in a strip $0\leq w\leq C/N$ above the interval $[a,b]$, requiring at most $C(N^{-1}\epsilon^{-2}+\epsilon^{-1})$ squares. Hence $N_\epsilon\leq C\epsilon^{-3/2}$.

For a lower bound, take the graphs with indices between a fixed sufficiently large $n_0$ and $c\epsilon^{-1/2}$, with $c>0$ small enough. Equation~\eqref{eq:si_spacing}, together with the uniform slope bound, makes their mutual Euclidean separation greater than the diagonal of an $\epsilon$-square. A square therefore cannot meet two of these graphs. Each graph projects onto the full interval $[a,b]$ and needs at least $(b-a)/\epsilon$ squares. There are at least $c'\epsilon^{-1/2}$ graphs, so $N_\epsilon\geq c''\epsilon^{-3/2}$.

The part of a zero family bounded away from $w=0$ is a compact real-analytic zero set, consisting of finitely many rectifiable arcs and isolated points; it adds at most dimension one. Taking a finite union of the families retains the upper bound, while any one family supplies the lower bound. \hfill$\square$

The result concerns the defined zero--resonance skeleton. An auxiliary constant-phase curve need not be a constant-value contour of the full response: both numerator factors and the denominator vary across the plane. No identification of these different contours is used in the proof.


A direct numerical check of Theorem S1 is shown in Fig.~\ref{fig:dim 1.5}: a power-law fit gives 1.48 for $n_{max} = 4096$, and the running exponent is flat at 1.49 between $\epsilon= 4\times10^{-4}$ and $1.5\times10^{-5}$. The crossover to exponent 1 at smaller $\epsilon$ is the finite-branch artifact described in the caption.

\section*{3. Crossings and the $4/3$ dimension}
\label{sec:si_popcorn}

\subsection*{Exact crossings and their local geometry}
\label{sec:si_crossings}

The connection formula and Wronskian~\cite{Olver2010} are
\begin{equation}
J_{-\nu}(x)=\cos(\pi\nu)J_\nu(x)-\sin(\pi\nu)Y_\nu(x),
\qquad J_\nu Y_\nu'-J_\nu'Y_\nu=\frac{2}{\pi x}.
\label{eq:si_connection}
\end{equation}
If both Bessel numerator factors vanish at real $x>0$, the first identity gives $\sin(\pi\nu)Y_\nu(x)=0$. The second excludes a common zero of $J_\nu$ and $Y_\nu$, so $\nu$ must be an integer. Conversely, $\nu=-m$ and $x=j_{m,k}$ make both factors vanish. This proves Eq.~\eqref{eq:crossing_positions} exactly, with the specified interval and frequency restrictions.

The two zero curves meet transversely. Let $j=j_{m,k}$, $d=J_m'(j)$ and $b_\nu=\partial_\nu J_\nu(j)|_{\nu=-m}$. Their gradients in $(\nu,\alpha)$ are $(b_\nu,(-1)^md)$ and $(-1)^m(b_\nu-\pi Y_m(j),d)$. The determinant is
\begin{equation}
(-1)^m\pi dY_m(j)=(-1)^{m+1}\frac2j\ne0.
\label{eq:si_transverse}
\end{equation}
The map from $(\Delta,\omega)$ to $(\nu,\alpha)$ is nonsingular for $\omega>0$, so the crossings remain transverse in physical coordinates.

At a crossing, the corresponding term in the Floquet series has zero residue. This does not remove the two-variable singularity. With $u=\nu+m$ and $v=\alpha-j$, separate that term to obtain
\begin{equation}
\mathcal S(\nu,\alpha)=\frac{J_m(\alpha)^2}{u}+R(\nu,\alpha),
\qquad R\text{ analytic near }(-m,j),\quad R(-m,j)=0.
\label{eq:si_local_response}
\end{equation}
The last identity follows by taking $\nu\to -m$ at fixed $\alpha=j$ in the Bessel-product representation. Since $J_m(j+v)=dv+O(v^2)$, the singular part contains $d^2v^2/u$. Along $v=0$ the response tends to zero, whereas along $v=\sqrt u$, $u\to0^+$, it tends to $d^2$. Thus a common numerator zero is not a smooth zero of the full response on the two-dimensional parameter plane.

\noindent\textbf{Theorem S2.}
For every fixed $0<a<b<1$, the crossing set defined in Eq.~\eqref{eq:si_sets} satisfies $\underline{\dim}_{\mathrm B}\mathcal C_I =\overline{\dim}_{\mathrm B}\mathcal C_I=4/3$. The proof below reduces the actual Bessel nodes to a known rational set by an explicit bi-Lipschitz correction. The external inputs are a Bessel phase bound~\cite{Filonov2024} and the full-popcorn-set dimension theorem~\cite{Chen2022}.

\subsection*{Reduction to the rational grid}
Define
\begin{equation}
F(r)=\frac{\sqrt{1-r^2}/r-\arccos r}{\pi},\qquad
F'(r)=-\frac{\sqrt{1-r^2}}{\pi r^2},\qquad
T(r,w)=\left(F(r)+\frac{w}{4r},\frac wr\right)=(X,Y).
\label{eq:si_map}
\end{equation}
Since $|F'|$ has positive lower and finite upper bounds on $[a,b]$, and $r$ is bounded away from zero, $T$ is bi-Lipschitz on any bounded strip $[a,b]\times[0,w_0]$. Its inverse is explicitly $r=F^{-1}(X-Y/4)$, $w=rY$. These bounds extend to the bottom boundary.

For the unwrapped phase in Sec~2, $\chi_m(j_{m,k})=\pi(k-1/2)$. Theorem~1.4 of Ref.~\cite{Filonov2024} implies, for $x>m$,
\begin{equation}
Q_m(x)-B_m(x)<\chi_m(x)<Q_m(x),\qquad
Q_m(x)=\sqrt{x^2-m^2}-m\arccos(m/x)-\frac\pi4,
\quad B_m(x)=\frac{3x^2+2m^2}{24(x^2-m^2)^{3/2}}.
\label{eq:si_phase_bound}
\end{equation}
At a crossing, $r=m/j_{m,k}$ and $w=1/j_{m,k}$, so
\begin{equation}
Y_{m,k}=\frac1m,\qquad X_{m,k}=\frac{k}{m}+e_{m,k},\qquad
0<e_{m,k}<\frac{C(r)}{m^2},\quad
C(r)=\frac{r(3+2r^2)}{24\pi(1-r^2)^{3/2}}.
\label{eq:si_node_error}
\end{equation}
Indeed, $Q_m(j)-\chi_m(j)=\pi m(X_{m,k}-k/m)$, which gives the inequality immediately. Set $C_I=\max_{a\leq r\leq b}C(r)<\infty$. This controls exact zeros uniformly, rather than replacing them by leading asymptotic zeros.

For each $m$, the allowed $k$ form a consecutive integer block, since $j_{m,k}$ increases with $k$. For sufficiently large $m$ the block contains at least two points. Choose $m_0\geq4C_I$ large enough for this property and for all the corresponding frequencies to fall below the fixed cutoff.
Equation~\eqref{eq:si_node_error} gives
\begin{equation}
\frac1{2m}\leq X_{m,k+1}-X_{m,k}\leq\frac3{2m}
\qquad(m\geq m_0).
\end{equation}
Define $h_m:\mathbb R\to\mathbb R$ by
$h_m(X_{m,k})=k/m$, linearly interpolate between consecutive points, and extend beyond each extreme point by a translation. Then
\begin{equation}
\|h_m-\mathrm{id}\|_\infty\leq C_I m^{-2},\qquad
\frac23\leq h_m'\leq2
\label{eq:si_row_maps}
\end{equation}
where derivatives are understood away from the interpolation vertices; the equivalent two-sided difference bounds hold everywhere.

For $y\in[1/(m+1),1/m]$, interpolate linearly in $y$ between $h_{m+1}$ and $h_m$, and set $h_0(x)=x$. The vertical Lipschitz bound is uniform because
\begin{equation}
\frac{\|h_m-h_{m+1}\|_\infty}{1/m-1/(m+1)}
\leq C_I\left(\frac{m+1}{m}+\frac{m}{m+1}\right)\leq3C_I.
\end{equation}
Consequently $H(x,y)=(h_y(x),y)$ is Lipschitz on $\mathbb R\times[0,1/m_0]$. Its inverse is Lipschitz as well: the lower horizontal difference bound $2/3$ in Eq.~\eqref{eq:si_row_maps}, combined with the vertical bound, controls the inverse horizontal displacement.
Thus $H$ is bi-Lipschitz and
\begin{equation}
(H\circ T)(r_{m,k},w_{m,k})=(k/m,1/m)
\qquad(m\geq m_0).
\label{eq:si_exact_grid}
\end{equation}
The finitely many smaller $m$ contribute only finitely many points in $[a,b]$ and cannot affect the positive box dimension. This step is why an $O(m^{-2})$ coordinate error is sufficient: its size is comparable to the spacing of the rows, allowing a uniformly controlled correction.

\subsection*{The 4/3 dimension}

\begin{figure}[t]
    \centering
    \includegraphics[width=1\linewidth]{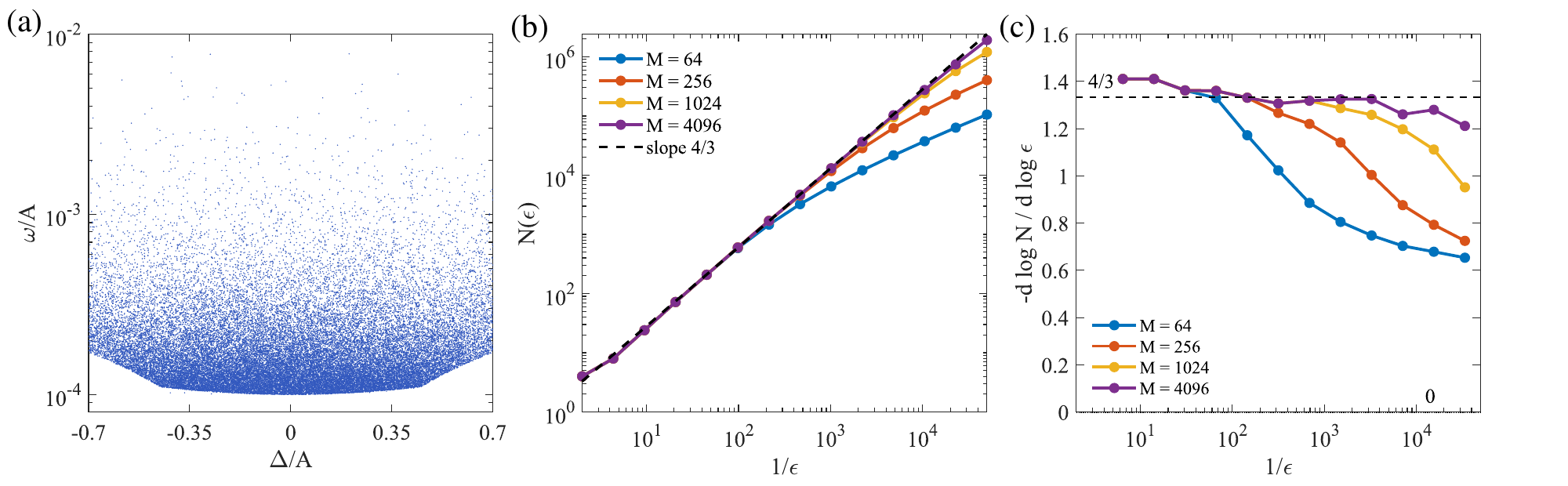}
    \caption{\textbf{Box count of the crossing set.} \textbf{(a)} Crossings $(r,w)=(m/j_{m,k},\,1/j_{m,k})$ of the two Bessel-zero families, Eq.~\eqref{eq:crossing_positions}, for $m\le4096$ in the window $\Delta/A\in[-0.7,0.7]$. We draw a uniform random sample of $4\times10^{4}$ of the $1.7\times10^{7}$ points, with the logarithmic $\omega/A$ axis. \textbf{(b)} Number $N(\epsilon)$ of $\epsilon$-squares met by the set versus $1/\epsilon$, for $M=64$, $256$, $1024$ and $4096$. \textbf{(c)} Running exponent $-\mathrm{d}\log N/\mathrm{d}\log\epsilon$ from the same data, on the same horizontal coordinates. And the box size runs from $5\times10^{-1}$ down to $2\times10^{-5}$. The black dashed line is the $\epsilon^{-4/3}$ power law (horizontal in \textbf{(c)}) and the dotted line marks $0$. Once the box size falls below the scale at which the retained orders can populate it, the count saturates and the exponent falls towards $0$.}
    \label{fig:dim 1.3}
\end{figure}

Let $L=F(b)$ and $U=F(a)$, so $L<U$, and let $Q$ denote the corrected positive-height node set. Equation~\eqref{eq:si_node_error} places $Q$ inside a bounded horizontal strip of the full rational grid. Conversely, every closed interval $J\subset(L,U)$ contains all nodes $(k/m,1/m)$ with $k/m\in J$ once $m$ is sufficiently large. To see this, apply Eq.~\eqref{eq:si_phase_bound} at $x=m/b$ and $x=m/a$. The continuous zero labels $\chi_m(x)/\pi+1/2$ at the two endpoints are $mL+1/4+O(m^{-1})$ and $mU+1/4+O(m^{-1})$.
Their strict monotonicity in $x$ includes every integer label between these endpoints. The fixed interior margin of $J$ absorbs both the phase error and endpoint rounding. This proves the claimed inclusion without an assumption about the arithmetic nature of $a$ or $b$.

The full popcorn set is
\begin{equation}
P=\{(p/q,1/q):p,q\in\mathbb N,\ 1\leq p<q\}
\cup([0,1]\times\{0\}).
\label{eq:si_popcorn_set}
\end{equation}
There is \emph{no coprimality restriction}. Theorem~2.1 of Chen, Fraser and Yu~\cite{Chen2022} proves that both its lower and upper box dimensions are $4/3$. This theorem includes the number-theoretic lower covering bound, not just a count of the nodes.

For completeness, its restriction to any nonempty horizontal interval has the same dimension. Choose integers $s,t$ with $t>0$ such that
$[s/t,(s+1)/t]\subset J$. The similarity
$(x,y)\mapsto((x+s)/t,y/t)$ sends $(p/q,1/q)$ to
$((p+sq)/(tq),1/(tq))$, a grid point above $J$.
If a large denominator is required, first apply the fixed bi-Lipschitz map $(x,y)\mapsto(x,y/N)$ with integer $N$; its image is still in the full grid, with denominator $Nq$. Therefore $\overline Q$ contains a bi-Lipschitz copy of $P$. For the upper bound, any bounded horizontal portion of the grid is covered by finitely many integer translates of $P$ and their boundary columns. Boundary columns have box dimension at most one and do not increase the bound. Monotonicity and finite stability of upper box dimension give
\begin{equation}
\frac43\leq\underline{\dim}_{\mathrm B}\overline Q
\leq\overline{\dim}_{\mathrm B}\overline Q\leq\frac43.
\end{equation}
Closure invariance and the bi-Lipschitz maps $H$ and $T$ prove Theorem S2.
\hfill$\square$


The original crossing set is countable, so its Hausdorff dimension is zero. Its only additional accumulation points are the entire segment $I\times\{0\}$: the rational grid becomes horizontally dense as $m\to\infty$, while every region bounded away from $\omega=0$ contains only finitely many nodes. Consequently
\begin{equation}
\overline{\mathcal C_I}=\mathcal C_I\cup(I\times\{0\}),\qquad
\dim_{\mathrm H}\mathcal C_I=0,\quad
\dim_{\mathrm H}\overline{\mathcal C_I}=1.
\end{equation}
These statements specify the box-counting sense of fractality used in the main text. They do not assert a noninteger Hausdorff dimension.

We check the dimensions by direct box counting (Fig.~\ref{fig:dim 1.3}, $M = 64–4096$). The exponent stays near $4/3$ over an intermediate range but never settles to a constant value, for the reason given in the caption; Fig.~\ref{fig:dim 1.3} is therefore a consistency check. The quantitative test used in the text is the node count, which converges as M grows.

\section*{4. Loss spectroscopy and data analysis}
\label{model}

\subsection*{Periodic dissipation under intensity-modulated light}

\begin{figure*}[b]
\centering
\IfFileExists{Fig1.pdf}{\includegraphics[width=\textwidth]{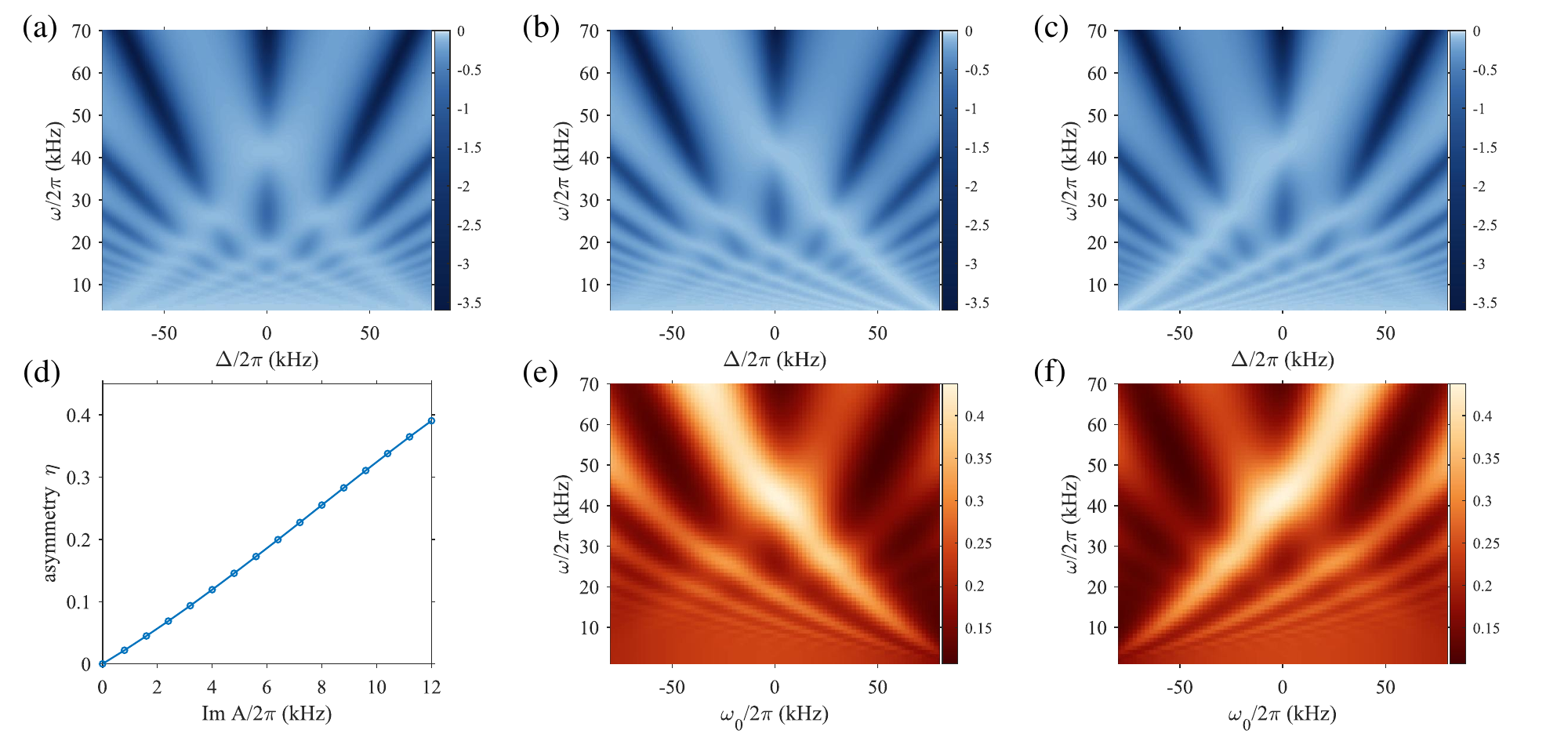}}{
\figureplaceholder{}}
\caption{\textbf{Response and atom loss for real and complex modulation amplitudes.}
\textbf{(a)} Imaginary part of the dimensionless response $S(\Delta,\omega)$ for $A/2\pi=100$ kHz, $\Gamma_{\mathrm{dc}}/2\pi=12$ kHz, and $\Gamma_{\rm ac}/2\pi=0$ kHz on the $(\Delta,\omega)$ plane. 
\textbf{(b)} $A/2\pi=100$ kHz, $\Gamma_{\rm dc}/2\pi=12$ kHz, and $\Gamma_{\rm ac}/2\pi=8$ kHz); panels \textbf{(a)} and \textbf{(b)} differ by a DC decay term.
\textbf{(c)} Same as \textbf{(b)} with $A$ reversed, $A/2\pi=-100$ kHz; the map is the mirror image of \textbf{(b)}, $\mathrm{Im}\,S_{(c)}(\Delta,\omega)=\mathrm{Im}\,S_{(b)}(-\Delta,\omega)$.
\textbf{(d)} Normalized asymmetry $\eta=\max_\Delta\lvert\mathrm{Im}\,S(\Delta)-\mathrm{Im}\,S(-\Delta)\rvert/\max_\Delta\lvert\mathrm{Im}\,S\rvert$ at $\omega/2\pi=40$ kHz versus $\Gamma_{\rm ac}$, with $\Gamma_{\rm dc}=2\pi\times4\ \mathrm{kHz} + \Gamma_{\rm ac}$, which promises $(\Gamma_{\rm dc}+\Gamma_{\rm ac}\cos \omega t)>0$.
\textbf{(e)}-\textbf{(f)} Remaining atom number $N$ from the atom-molecule interaction dynamics: $\alpha/2\pi=1.0\times10^4\mathrm{s^{-1}}$, $\Gamma_{\rm dc}/2\pi=30\mathrm{kHz}$, $\Gamma_{\rm ac}/2\pi=20\mathrm{kHz}$, 5 ms, initial state is atomic state, $A/2\pi=+100$ kHz for \textbf{(e)} and $A/2\pi=-100$ kHz for \textbf{(f)}; the two differ only in the sign of $A$.}
\label{fig:corrected_response}
\end{figure*}

Our modulation laser frequencies are detuned by several hundred GHz from the \(6S_{1/2}\) to \(6P_{3/2}\) transition, and by $\sim$1~GHz from the ground $4g(4)$ Feshbach molecular state to the nearest excited molecular manifolds. These bound-to-bound transitions enable a larger light shift with a moderate light intensity while also introducing additional dissipation due to the decay of excited states. By adiabatically eliminating the excited states, the contributions from the excited states are:
\begin{equation}
   d_{e}(t)=\sum_n-\frac{|\Omega_n(t)|^2}{\delta_n-i\gamma_n/2}=\sum_n-\frac{|\Omega_n(t)|^2}{\delta_n^2+\gamma_n^2/4}(\delta_n+i\gamma_n/2), 
\end{equation} 
where $\delta_n$, $\gamma_n$, and $\Omega_n(t)$ are the detuning, decay rate, and Rabi frequency of the corresponding excited states. Modulated intensity leads to modulated Rabi frequency and the modulated decay rate of the $4g(4)$ molecular state; thus, the complex light shift is given as: 
\begin{equation}
A_{\rm dc} + A\cos\omega t
 -\frac{i}{2}\bigl(\Gamma_{\rm dc}+\Gamma_{\rm ac}\cos\omega t\bigr),
\end{equation}
where the time origin is chosen at the maximum laser intensity, $\Gamma_{\rm dc}$ is the average decay rate, $\Gamma_{\rm ac}$ is the modulation amplitude of the decay rate, and they satisfy $\Gamma_{\rm dc}\ge \Gamma_{\rm ac}\ge0$.
The AC decay rate has a fixed phase relative to the intensity, whereas the signed shift $A$ can be changed with laser frequency. This will explain why reversing the light shift interchanges the high-contrast families in the atom-number maps.

In a driven two-level system, the evolution is governed by two Floquet modes with quasienergies $\mathcal{E}_1(\Delta,A)$ and $\mathcal{E}_2(\Delta,A)$. Since a Floquet mode of quasienergy $\mathcal{E}$ evolves as $\exp(-i\mathcal{E} t)$, its population decays at the rate $-2\mathrm{Im}\mathcal{E}$. At long times, the mode with the smaller $-2\mathrm{Im}\mathcal{E}$ dominates and determines the response of the system.

Without loss of generality, let $g$ be a real number. The two-level Hamiltonian in the main text is 
\begin{equation}
\frac{H(t)}{\hbar}=
\left[\Delta+A\cos(\omega t)-\ii\frac{\Gamma_{\rm dc}}{2}\right]
\lvert2\rangle\langle2\rvert
+g\lvert1\rangle\langle2\rvert+g\lvert2\rangle\langle1\rvert.
\end{equation}
The half-period time translation $K = \mathds{1}\otimes(t\rightarrow t+T/2)$ satisfies $K\mathcal{H}(\Delta,-A)K^{-1}=\mathcal{H}(\Delta,A)$, where $\mathcal{H}=H(t)-i\hbar \partial_t$ is Floquet Hamiltonian in the Sambe space (the Hilbert space tensored with the space of $T$-periodic functions)~\cite{Shirley1965,Sambe1973}. The particle-hole symmetry $P\equiv\sigma_z\ C$ gives $P \mathcal{H}(\Delta,A) P^{-1}=-\mathcal{H}(-\Delta,-A)$, where $\sigma_z$ is the Pauli operation and $C$ is the complex conjugation~\cite{PhysRevB.93.075405}. Here, $K$ and $P$ commute with each other, $K^2=\mathds{1}$, $P^2=\mathds{1}$, so that $\{\mathds{1},K,P,PK\}\cong\mathbb{Z}_2\times\mathbb{Z}_2$; this guarantees the symmetry properties of the quasienergy with respect to $\Delta$ and $A$, i.e., $\mathcal E(\Delta,A)=\mathcal E(\Delta,-A)$, $\mathcal E(\Delta,A)=-\mathcal E^*(-\Delta,-A)$, and $\mathcal E(\Delta,A)=-\mathcal E^*(-\Delta,A)$.

The time-dependent decay $\Gamma_{\rm ac}\cos\omega t$ breaks the symmetries of $K$ and $PK$, leading to the asymmetric quasienergy spectrum in the $(\Delta,\omega)$ plane, but still preserves the particle-hole symmetry $P$. The symmetry group is therefore reduced from $\mathbb{Z}_2\times\mathbb{Z}_2$ to $\mathbb{Z}_2$. The above properties are exhibited by the dimensionless second-order perturbative Floquet quasienergy $\mathcal S(\Delta,\omega)$ in Fig.~\ref{fig:corrected_response}.

\begin{figure*}[b]
\centering
\includegraphics[width=1\textwidth]{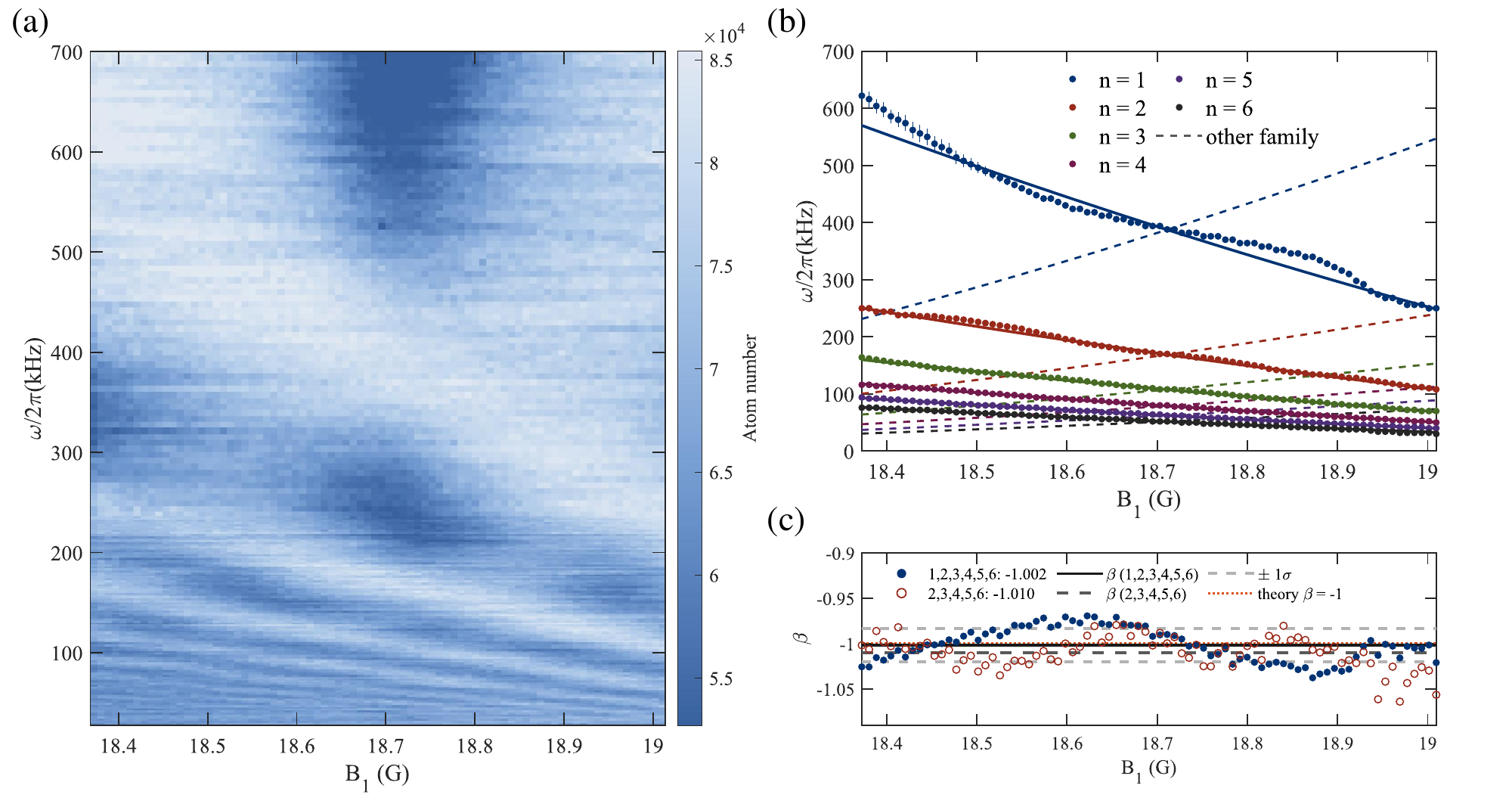}
\caption{\textbf{The interference-zero skeleton of the loss map and its power law.}
 \textbf{(a)} Atom number plotted against the
    coordinates $B_1$ and $\omega/2\pi$, with
    $ A/2\pi=931.8\pm2.2$~kHz.
    \textbf{(b)} Positions of the remaining atom number peaks fitted column by column, compared with the ideal Bessel-zero curves. Solid curves denote the family present in the data ($n=1$--$6$); dashed curves denote the mirror family removed by the modulated dissipation, drawn in the same color for the same $n$.
    \textbf{(c)}  Power-law exponent $\beta$ of $\omega\propto(n-1/4)^{\beta}$, obtained separately for every column from the peaks of the fitted model curves and shown for $n=1$--$6$ (filled circles, solid line) and for $n=2$--$6$ (open circles, dashed line). The horizontal lines mark the mean over the eighty columns, $\beta=-1.002\pm 0.019$ ($n=1$--$6$) and $\beta=-1.010\pm0.018$ ($n=2$--$6$), and the red dotted line represent the ideal line $\beta=-1$.}
\label{figS:fine}
\end{figure*}

\subsection*{Atom-molecule coupling model for data fitting}


In the linear two-level model described above, we derive analytical results that help elucidate the nature of the symmetric and asymmetric dissipation responses.
To better describe the atom-loss process in a modulated condensate, we include the nonlinear effects between atoms and molecules. Within the mean-field treatment, we denote the atomic field amplitude by $\psi_a$ and the molecular field amplitude by $\psi_m$. The dynamical equations under modulation are given by:

\begin{equation}
\begin{aligned}
i\hbar\frac{\partial \psi_{a}}{\partial t}&=\left( g_{a,a}|\psi_a|^2+g_{a,m}|\psi_m|^2\right)\psi_{a}
+2\alpha^*\hbar\psi_{a}^*\psi_{m}, \\
i\hbar\frac{\partial \psi_{m}}{\partial t}+i\hbar\frac{\Gamma}{2}\psi_{m}
&=\left[\hbar \Delta+\hbar A\cos(\omega t)\right]\psi_{m}+\left( g_{m,m}|\psi_m|^2+g_{m,a}|\psi_a|^2\right)\psi_{m}+
\alpha\hbar\psi_{a}^2.
\end{aligned}
\label{eq:MF}
\end{equation}
Here, $\Delta$ is the static detuning, $\hbar A\cos \omega t$ is the modulated energy shift, $\Gamma = \Gamma_{\rm dc}+\Gamma_{\rm ac}\cos\omega t$ is the decay rate of the molecule, $\alpha$ is the coherent coupling between the atomic field and the molecular field, and $g_{ij}$ are the mean-field interactions between the fields. The mean-field interactions of atoms and molecules are small and neglected in our theoretical simulation. The ground $4g(4)$ Feshbach molecular state is individually stable, while bound-to-bound transitions in optical modulation contribute to the main large nonzero $\Gamma$. Other loss mechanisms, such as Floquet excitation to higher momentum modes and atom-molecule collisions, are neglected in the optical modulation. All experimental data for optical modulation are fitted using Eq.~(\ref{eq:MF}) with the treatment mentioned above.

\subsection*{Extraction of interference-zero branches}

\begin{figure*}
\centering
{\includegraphics[width=\textwidth]{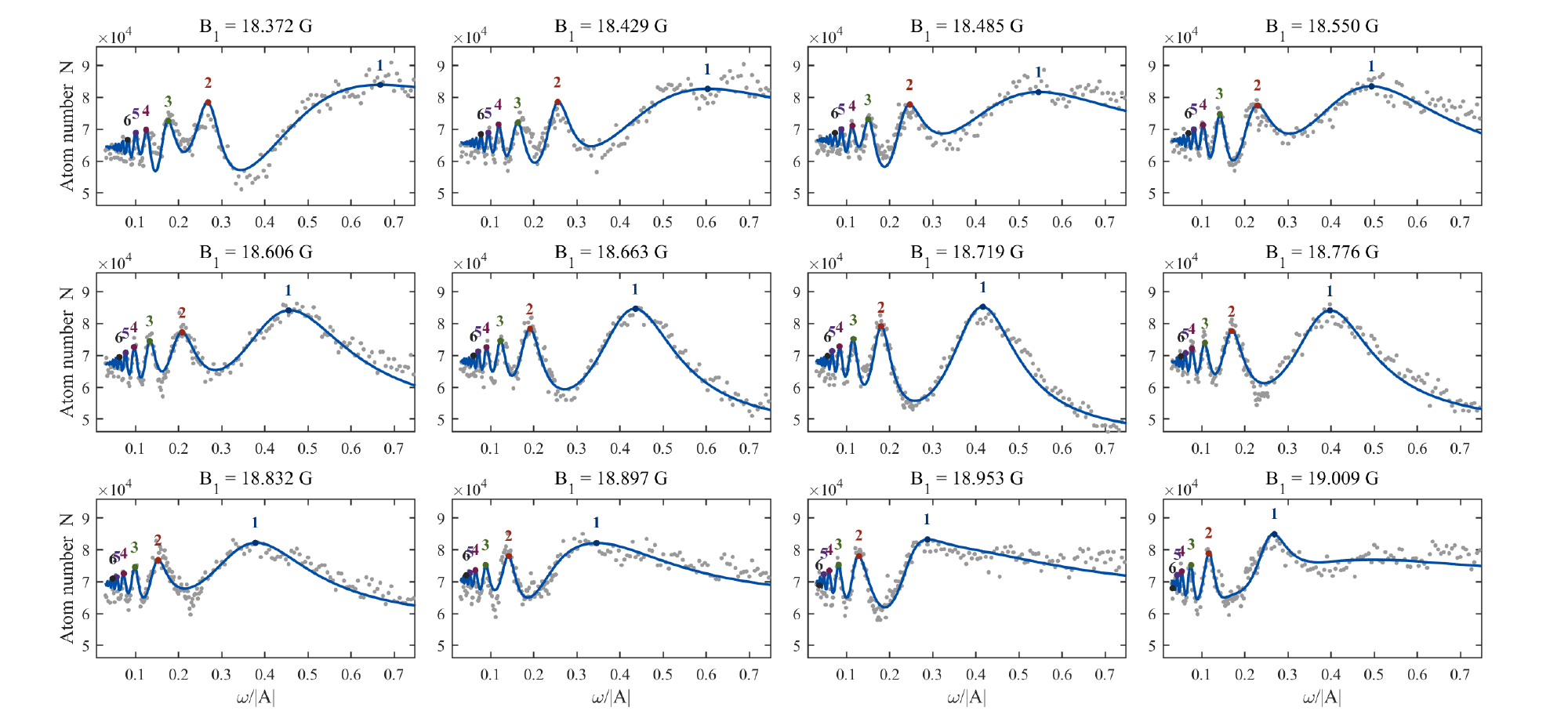}}{
}
\caption{
\textbf{Fit for different magnetic fields.} 
Twelve scans under different magnetic fields, evenly spaced in magnetic field $B_1$. Grey dots are measured atom number $N$ versus $\omega/|A|$. Colored points mark the peaks of each fitted curve, and the numbers give the branch index $n=1,\dots,6$. The branch $n=1$ sits on the broad arch, and $n\ge2$ sit on the low-frequency oscillation peaks. }
\label{fig:all_fit}
\end{figure*}

For the $A/2\pi=931.8\pm2.2\,\mathrm{kHz}$ contrast-sharpened map shown in Fig.~\ref{fig2}(e), the original data are presented in Fig.~\ref{figS:fine}(a). The broad principal local maximum branch is assigned $n=1$, and the successive lower-frequency branches are assigned $n=2,\ldots,6$. The positions of the local maxima are extracted from the fitted results using the original data and the atom-molecule coupling model, as shown in Fig.~\ref{figS:fine}(b). Fig.~\ref{fig:all_fit} shows the fit quality and how the maxima are extracted.
Measurements with a finite resolution probe only a finite number of distinguishable branches and crossings. Their positions, relative ordering, and scaling over that range can test the theory but do not constitute observation of an infinite hierarchy.

To verify the validity of Eq.~\eqref{eq:si_branch}, we fit the exponent $\beta$ of the curve $\omega_n(B)=C(B)(n-1/4)^\beta$. As shown in Fig.~\ref{figS:fine}(c), including $n=1$ through 6 gives a column-averaged exponent of $-1.002 \pm 0.019$, while using branches 2 through 6 gives $-1.010 \pm 0.018$. These two fits check how much the result depends on branch order and how sensitive it is to the broad first branch. Both fits use extrema from the same traces, so their uncertainties are not independent and should not be combined. This gives us an estimate of the branch accumulation. 

\subsection*{The dissipation spectroscopy under different modulation amplitude}

\begin{figure}
    \centering
    \includegraphics[width=0.8\linewidth]{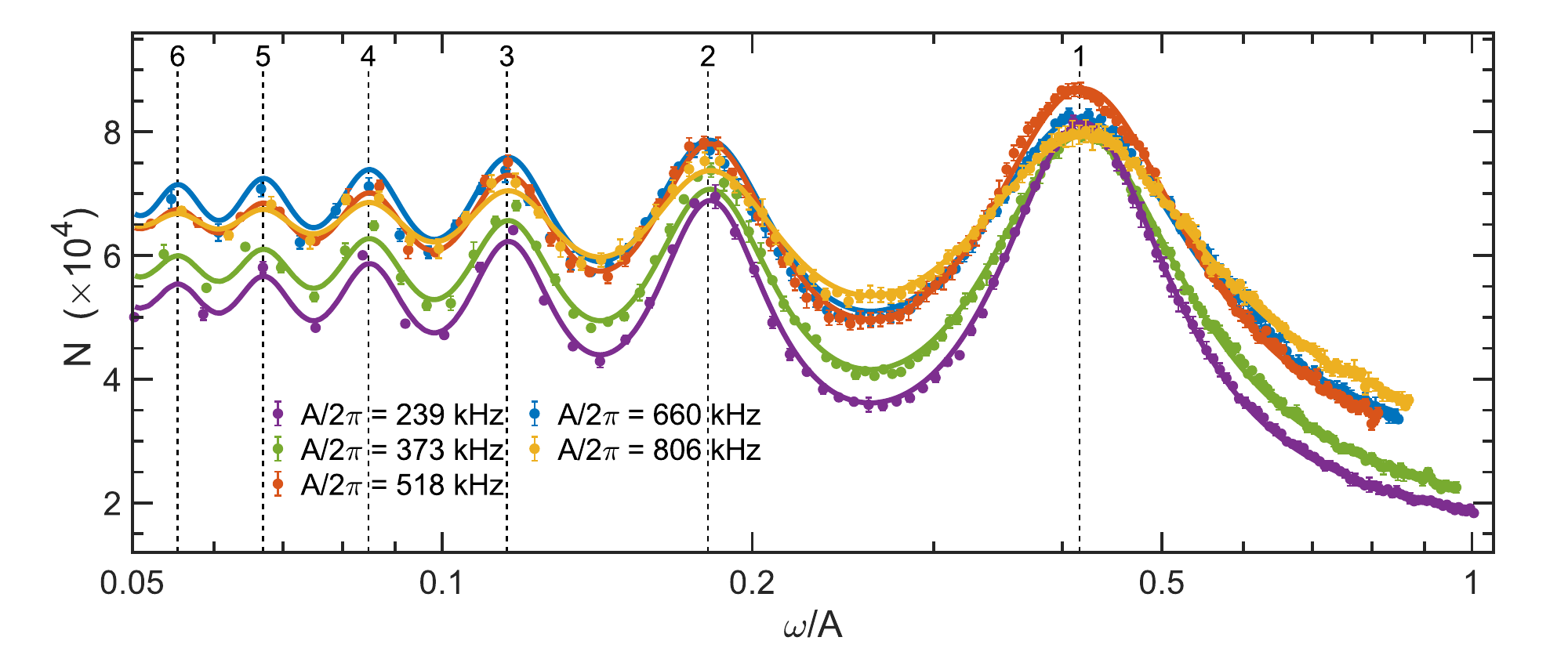}
    \caption{\textbf{Atom-loss spectra for five modulation amplitudes.}
    With the five scans spanning $A/2\pi = 238–807 \mathrm{kHz}$, we scan the atom loss at $\Delta=0$. Solid lines are fits according to the atom–molecule coupling model Eq.~\eqref{eq:MF}. Dotted vertical lines mark the zeros of the Bessel function, $\omega/A = 1/j_{0,k}$. All five scans peak at the same set of lines once the frequency axis is scaled.}
    \label{fig:scale}
\end{figure}

\begin{figure*}
\centering
{\includegraphics[width=1\textwidth]{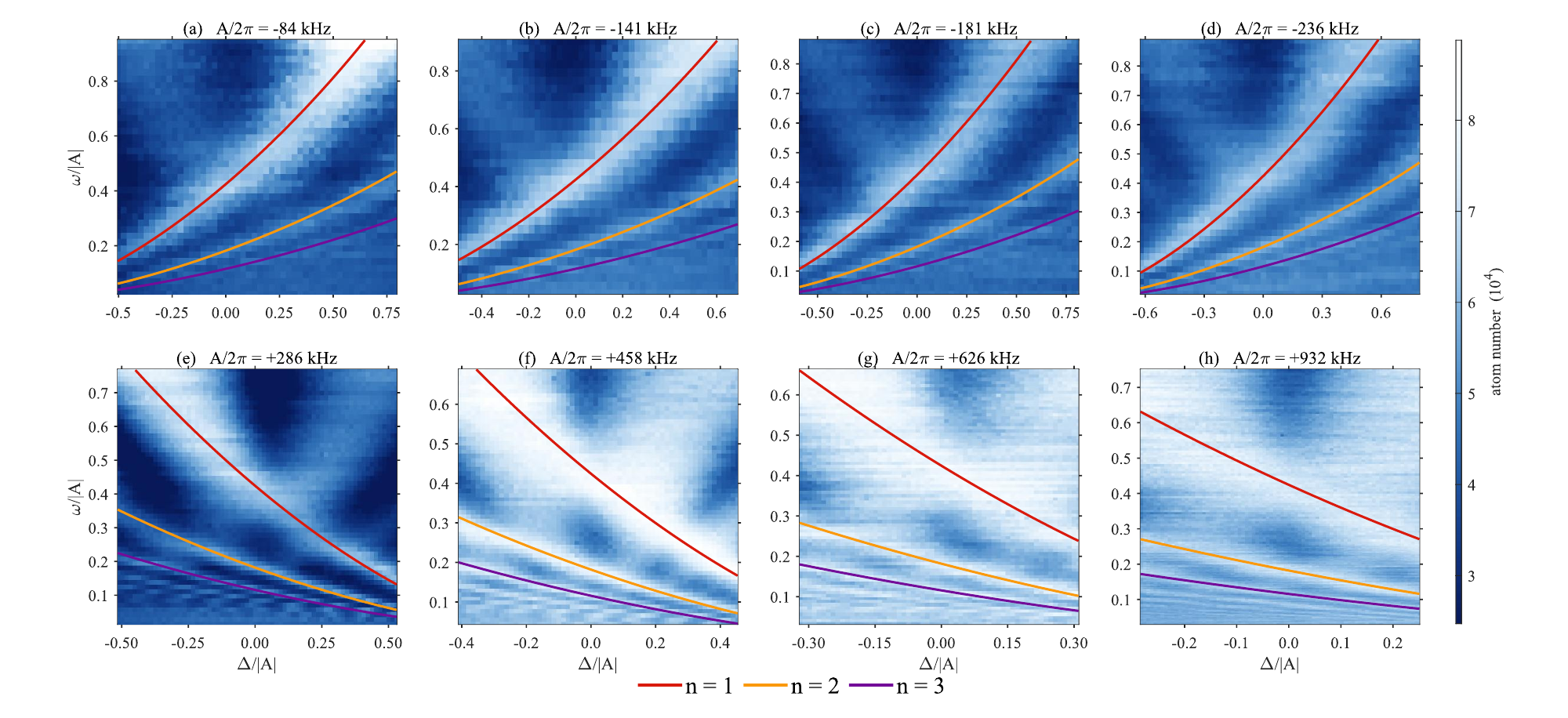}}{
}
  \caption{\textbf{The loss-suppression geometry in the scaled coordinates.}
  Measured atom-number distributions versus the dimensionless detuning $\Delta/|A|$ and the modulation frequency   $\omega/|A|$, for eight scans recorded at different modulation amplitudes.
  (\textbf{a}--\textbf{d}) Negative modulation amplitude, $A/2\pi=-84$, $-141$, $-181$ and $-236$~kHz, described by the $\Psi^{-}$ family of interference zeros; (\textbf{e}--\textbf{h}) positive amplitude, $A/2\pi=+286$, $+458$, $+626$ and $+932$~kHz, $\Psi^{+}$ family. The colored curves are the branch positions $w_n(r)=\Psi^{\pm}(r)/[\pi(n-1/4)]$, with $\Psi^{\pm}$ evaluated for the family indicated: $n=1$ (red), $n=2$ (orange) and $n=3$ (purple).}
  \label{fig:S4}
\end{figure*}

According to Eq.~\eqref{eq:physical_response}, the loss spectrum scales proportionally with the modulation amplitude $A$. As shown in Fig~\ref{fig:scale}, the remaining atom number at $\Delta=0$ for different modulation amplitudes obeys a scaling law: the positions of the peaks only depend on $A/\omega$. The five scans in Fig.~\ref{fig:scale}, spanning $A/2\pi = 238$--$807~\mathrm{kHz}$, collapse onto a common structure when plotted against $\omega/A$, every maximum falling on $\omega/A = 1/j_{0,k}$.


The data used in Fig.~\ref{fig3} are shown in Fig.~\ref{fig:S4}.  Fig.~\ref{fig:S4} shows the loss maps for eight modulation amplitudes, $|A|/2\pi = 84$--$932$~kHz, plotted in the scaling coordinates $\Delta/|A|$ and $\omega/|A|$. The curves in the maps are the exact Bessel zeros, and the two families of curves correspond to the two signs of $A$. In every panel, the measured ridges follow the predicted branches, and the common $N$ color scale shows that the geometry does not change with $A$. It is obvious that as the modulation amplitude $A$ gradually increases, the higher-order interference fringes become increasingly clear. 

\section*{5. Eddy-current attenuation of the modulated magnetic field}

In Fig.~\ref{fig4}, energy modulation is provided by a modulated magnetic field from Helmholtz coils. Since the BEC sample is prepared inside a metallic vacuum chamber, wall eddy currents produce a counter-field that attenuates and phase-shifts the field the sample experiences. Therefore, the energy shift in Eq.~\eqref{eq:Hamiltonian} is corrected as $A(\omega)\cos \omega t$,
where $A(\omega)$ is a frequency-dependent modulation amplitude rather than a constant. As a result, the loss-suppression branches in Fig.~\ref{fig4} are distorted compared to the zeros of $J_\nu(\alpha)$ and $J_{-\nu}(\alpha)$ with constant modulation amplitude. 

Here, we employ a simple model to semi-quantitatively describe the influence of the eddy current. 
If we model the chamber in our experiment as a thin cylindrical wall of radius $a$, conductivity $\sigma$, and with the applied field $B_a(t)=B_0e^{i\omega t}$. The current density is $j=\sigma E=-i\frac{\sigma\omega a}{2}B_{\rm tot}$, where $B_{\rm tot}$ is the total magnetic field. For simplicity, the magnetic field produced by the eddy current $B_e$ is estimated as $B_{\rm e}=\mu_0 dj=-i\omega\tau B_{\rm tot}$, with $\tau=\frac{\mu_0\sigma da}{2}$, where $d$ is a characteristic length. Combined with $B_{\mathrm{tot}} = B_a + B_e$, the total magnetic field is $B_{\rm tot}=B_0/(1+i\omega\tau)$.

\begin{figure*}[b]
\centering
{\includegraphics[width=1\textwidth]{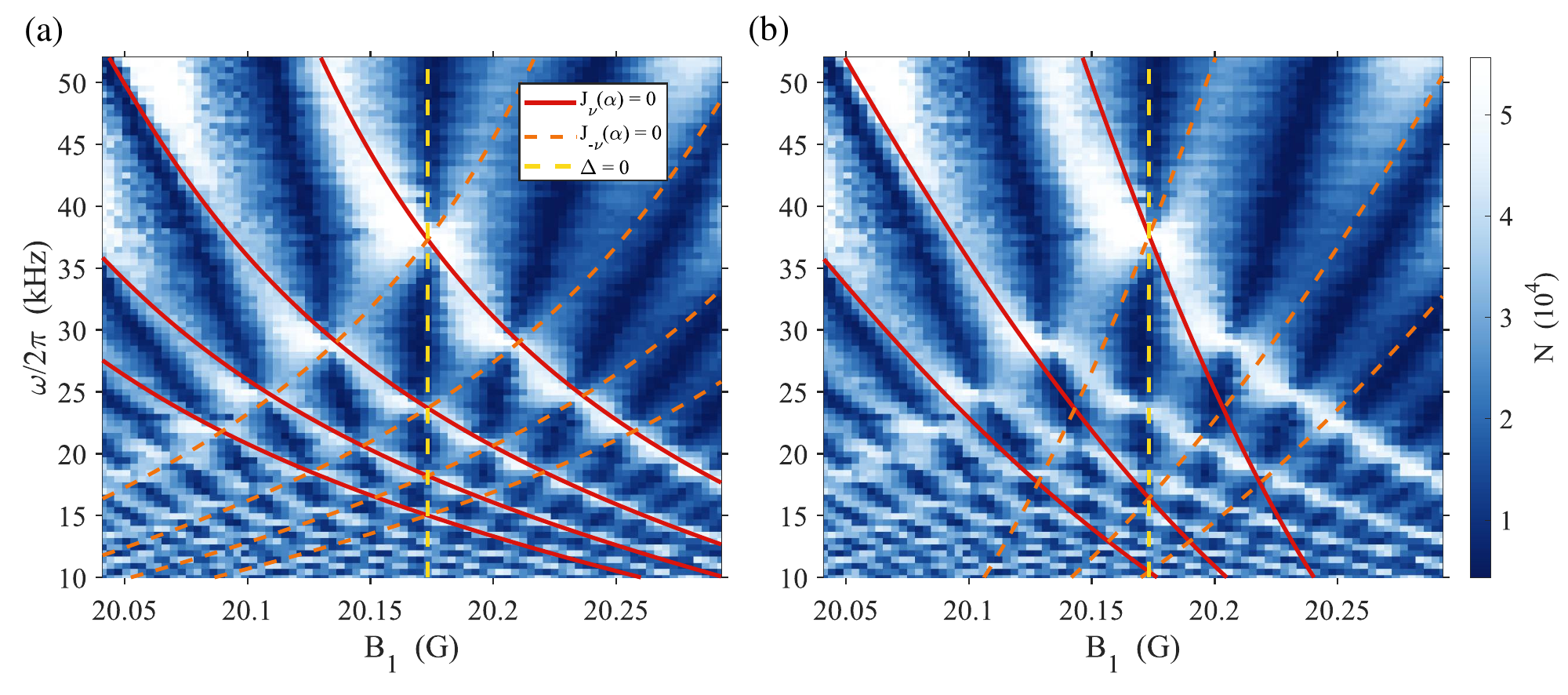}}{
}
  \caption{\textbf{Compressed Bessel-zero curves in the magnetic modulation map.}
 \textbf{(a)} Atom number versus magnetic field $B_{1}$ and modulation frequency $\omega/2\pi$. The color scale gives the atom number in units of $10^4$; the yellow dashed line marks the resonance condition $\Delta=0$ ($B_1=20.173$ G). The curves are the locations of the Bessel zeros $J_{-\nu}[A(\omega)/\omega]=0$ (solid) and $J_{\nu}[A(\omega)/\omega]=0$ (dashed), with $\nu=-\Delta/\omega$. Frequency-dependent modulation amplitude $A(\omega)=A_0/\sqrt{1+(\omega/\omega_c)^2}$ with $A_0/2\pi=267$ kHz and $\omega_c/2\pi=13.3$ kHz. \textbf{(b)} The same map with a frequency-independent amplitude $A/2\pi=90.5$ kHz, determined by requiring the first zero at 37.7 kHz. The predicted crossings no longer follow the observed local loss minima, showing that the frequency dependence of $A$ is required to describe the 2D map. }
  \label{fig:eddy}
\end{figure*}

Since the modulation amplitude is proportional to the field, we have

\begin{equation}
    A(\omega)=\frac{A_0}{\sqrt{1+(\omega/\omega_c)^2}}
    \label{eq:eddy}
\end{equation}
which is the low-frequency thin-wall limit of the eddy-current response~\cite{477342,Podobedov2009}, with characteristic frequency $\omega_c=1/\tau$. 
From a comparison of the coil current measured under DC and AC conditions, we infer that the corresponding modulation amplitude \(A_0\) in Fig.~\ref{fig:eddy} is about \(2\pi\times500\,\mathrm{kHz}\). By fitting the Bessel zeros of $J_0(A(\omega)/\omega)$ with Eq.~\eqref{eq:eddy} to the measured frequencies of local loss minima at $\Delta=0$, we obtain the modulation amplitude $A_0/2\pi=267\mathrm{kHz}$ and the characteristic frequency $\omega_c/2\pi=13.3\mathrm{kHz}$. We attribute this discrepancy to the complexity of the eddy current distribution in the vacuum system. 

As shown in Fig.~\ref{fig:eddy} (a), the compressed Bessel-zero curves agree well with the loss-suppression branches, especially in the regions below the \(n=1\) branches of the two families.
If we assume a constant modulation amplitude $A$ that makes the first local loss minimum at $\Delta=0$ meet the first zero-order Bessel root, the theoretical curves do not match the experimental results, as shown in Fig.~\ref{fig:eddy}(b).

The value of the measured remaining atom number in the magnetic modulation map is obviously asymmetric with respect to $\Delta=0$. In the region above the $n=1$ zero curves $J_{\pm\nu}(\alpha)=0$, the loss-suppression branches located on the left part of the map are much brighter than those located on the right part. The asymmetry with respect to $\Delta=0$ is also clear in the region below the $n=1$ zero curves $J_{\pm\nu}(\alpha)=0$.


For magnetic modulation, atom-molecule collisions, molecule-molecule collisions, and Floquet dissipation can cause loss. Parameter-dependent Floquet dissipation to higher momentum modes or open channels is one of the mechanisms that can lead to the asymmetric features. For $\Delta>0$ (i.e., right part of the map), an initial pair of atoms can be coupled to the molecular state by absorbing $m>0$ drive quanta near $\Delta=m\omega$ and dissociated directly into a pair of free atoms with a higher kinetic energy of $m\hbar\omega$. For $\Delta<0$ (i.e., left part of the map), an initial pair of atoms can be coupled to the molecular state by emitting $m>0$ drive quanta near $\Delta=-m\omega$ and dissociated into a pair of free atoms with a higher kinetic energy by absorbing at least $m+1$ drive quanta, which leads to a decay rate suppressed by the square of the corresponding $m+1$-order Bessel factor. The weaker decay rate can lead to a better contrast near resonance in the left part, while the response in the right part is broadened.

\section*{6. Bessel zeros in the complex scattering length map}
\begin{figure*}[htbp]
\centering
{\includegraphics[width=1\textwidth]{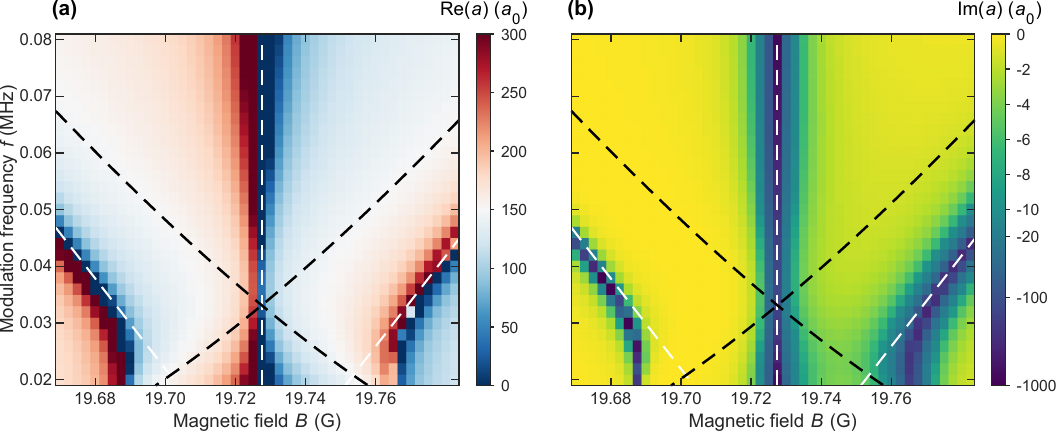}}{
}
  \caption{\textbf{Complex scattering length under a magnetic modulation of $B_{\rm ac}=0.1$~G.}
 \textbf{(a)} Real part of the scattering length. \textbf{(b)} Imaginary part of the scattering length. The white dashed lines indicate the integer-order resonances, and the dark dashed lines indicate the Bessel zero curves. These lines are determined with the parameters: zero detuning at 19.7275~G and a $4g(4)$ differential magnetic moment of 0.797~MHz/G. At zero detuning, the magnetic Feshbach resonance is suppressed near the first Bessel zero of $J_0$. The suppression effect near the crossings of the first-order resonances and the Bessel zero curves is also visible.}
  \label{fig:scattering}
\end{figure*}

The destructive interference is also visible in the complex scattering length map under magnetic modulation. Using the coupled-channel calculation method described in the supplementary materials of Ref.~\cite{WangMWIT}, a map of the complex scattering length for $|F=3,m_F=3\rangle$ is obtained under a magnetic modulation of $B_{\rm ac}=0.1$~G, as shown in Fig.~\ref{fig:scattering}. Here, the molecular angular momentum of their relative motion, $L$, is truncated to 4, and the photon number (or drive quantum number) $N$ is truncated to 5, which is sufficient for the modulation frequency range in Fig.~\ref{fig:scattering}.

In Fig.~\ref{fig:scattering}, the calculated zero static detuning of the $4g(4)$ resonance, which depends on the potential parameters used, is at 19.7275~G and deviates slightly from the experimental value of 19.84~G. The white dashed lines indicate the integer-order resonances, and the dark dashed lines indicate the Bessel zero curves. At zero detuning (along the corresponding white dashed line), the magnetic Feshbach resonance is suppressed near the first Bessel zero of $J_0$, where the white dashed line crosses the black dashed lines. The suppression effect near the crossings of the first-order resonances and the Bessel zero curves is also visible. The fractal interaction structures are therefore expected in the limiting case.
In addition, the asymmetric features are evident in Fig.~\ref{fig:scattering}(b), where the left side of the map has better contrast.


\begin{thebibliography}{99}


\bibitem{Ketzmerick1996}
Ketzmerick, R. Fractal conductance fluctuations in generic chaotic cavities. \textit{Phys. Rev. B} \textbf{54}, 10841 (1996).


\bibitem{Sachrajda1998}
Sachrajda, A. S., Ketzmerick, R., Gould, C., Feng, Y., Kelly, P. J., Delage, A., \& Wasilewski, Z. Fractal conductance fluctuations in a soft-wall stadium and a Sinai billiard. \textit{Phys. Rev. Lett.} \textbf{80}, 1948 (1998).

\bibitem{Crook2003}
Crook, R., Smith, C. G., Graham, A. C., Farrer, I., Beere, H. E., \& Ritchie, D. A. Imaging fractal conductance fluctuations and scarred wave functions in a quantum billiard. \textit{Phys. Rev. Lett.} \textbf{91}, 246803 (2003).

\bibitem{vanVeen2016}
van Veen, Edo, Yuan, Shengjun, Katsnelson, Mikhail I., Polini, Marco, \& Tomadin, Andrea. Quantum transport in Sierpinski carpets. \textit{Phys. Rev. B} \textbf{93}, 115428 (2016).

\bibitem{Kempkes2019}
Kempkes, S. N., Slot, M. R., Freeney, S. E., Zevenhuizen, S. J. M., Vanmaekelbergh, D., Swart, I., \& Smith, C. Morais. Design and characterization of electrons in a fractal geometry. \textit{Nature Physics} \textbf{15}, 127--131 (2019).

\bibitem{Xu2021}
Xu, Xiao-Yun, Wang, Xiao-Wei, Chen, Dan-Yang, Smith, C. Morais, \& Jin, Xian-Min. Quantum transport in fractal networks. \textit{Nature Photonics} \textbf{15}, 703--710 (2021).

\bibitem{Tanese2014}
Tanese, D., Gurevich, E., Baboux, F., Jacqmin, T., Lema\^{\i}tre, A., Galopin, E., Sagnes, I., Amo, A., Bloch, J., \& Akkermans, E. Fractal energy spectrum of a polariton gas in a Fibonacci quasiperiodic potential. \textit{Phys. Rev. Lett.} \textbf{112}, 146404 (2014).

\bibitem{Viebahn2019}
Viebahn, Konrad, Sbroscia, Matteo, Carter, Edward, Yu, Jr-Chiun, \& Schneider, Ulrich. Matter-wave diffraction from a quasicrystalline optical lattice. \textit{Phys. Rev. Lett.} \textbf{122}, 110404 (2019).

\bibitem{Yao2019}
Yao, Hepeng, Khoudli, Alice, Bresque, L\'ea, \& Sanchez-Palencia, Laurent. Critical behavior and fractality in shallow one-dimensional quasiperiodic potentials. \textit{Phys. Rev. Lett.} \textbf{123}, 070405 (2019).



\bibitem{Schreiber1991}
Schreiber, Michael, \& Grussbach, Heiko. Multifractal wave functions at the Anderson transition. \textit{Phys. Rev. Lett.} \textbf{67}, 607--610 (1991).

\bibitem{Burmistrov2013}
Burmistrov, I. S., Gornyi, I. V., \& Mirlin, A. D. Multifractality at Anderson transitions with Coulomb interaction. \textit{Phys. Rev. Lett.} \textbf{111}, 066601 (2013).

\bibitem{GarciaMata2017}
Garc\'{\i}a-Mata, I., Giraud, O., Georgeot, B., Martin, J., Dubertrand, R., \& Lemari\'e, G. Scaling theory of the Anderson transition in random graphs: Ergodicity and universality. \textit{Phys. Rev. Lett.} \textbf{118}, 166801 (2017).

\bibitem{Zhao2019}
Zhao, K., Lin, H., Xiao, X. \textit{et al.} Disorder-induced multifractal superconductivity in monolayer niobium dichalcogenides. \textit{Nat. Phys.} \textbf{15}, 904--910 (2019). 

\bibitem{Mace2019}
Mac\'e, Nicolas, Alet, Fabien, \& Laflorencie, Nicolas. Multifractal scalings across the many-body localization transition. \textit{Phys. Rev. Lett.} \textbf{123}, 180601 (2019).

\bibitem{Lindinger2019}
Lindinger, Jakob, Buchleitner, Andreas, \& Rodr\'{\i}guez, Alberto. Many-body multifractality throughout bosonic superfluid and Mott insulator phases. \textit{Phys. Rev. Lett.} \textbf{122}, 106603 (2019).


\bibitem{Berry1996}
Berry, M. V. Quantum fractals in boxes. \textit{J. Phys. A: Math. Gen.} \textbf{29}, 6617 (1996).

\bibitem{Wojcik2000}
W\'ojcik, Daniel, Bia\l{}ynicki-Birula, Iwo, \& \.Zyczkowski, Karol. Time evolution of quantum fractals. \textit{Phys. Rev. Lett.} \textbf{85}, 5022--5025 (2000).

\bibitem{Casati2000}
Casati, Giulio, Guarneri, Italo, \& Maspero, Giulio. Fractal survival probability fluctuations. \textit{Phys. Rev. Lett.} \textbf{84}, 63--66 (2000).

\bibitem{Benenti2001}
Benenti, Giuliano, Casati, Giulio, Guarneri, Italo, \& Terraneo, Marcello. Quantum fractal fluctuations. \textit{Phys. Rev. Lett.} \textbf{87}, 014101 (2001).

\bibitem{Carlo2005}
Carlo, Gabriel G., Benenti, Giuliano, Casati, Giulio, \& Shepelyansky, Dima L. Quantum ratchets in dissipative chaotic systems. \textit{Phys. Rev. Lett.} \textbf{94}, 164101 (2005).

\bibitem{Dunlap1986}
Dunlap, D. H., \& Kenkre, V. M. Dynamic localization of a charged particle moving under the influence of an electric field. \textit{Phys. Rev. B} \textbf{34}, 3625--3633 (1986).

\bibitem{Lignier2007}
Lignier, H., Sias, C., Ciampini, D., Singh, Y., Zenesini, A., Morsch, O. \& Arimondo, E. Dynamical control of matter-wave tunneling in periodic potentials.
\textit{Phys. Rev. Lett.} \textbf{99}, 220403 (2007).

\bibitem{Eckardt2017}
Eckardt, A. Colloquium: atomic quantum gases in periodically driven optical lattices. \textit{Rev. Mod. Phys.} \textbf{89}, 011004 (2017).

\bibitem{PhysRevLett.67.516}
Grossmann, F., Dittrich, T., Jung, P. \& H\"anggi, P. Coherent destruction of tunneling.
Phys. Rev. Lett. \textbf{67}, 516 (1991).

\bibitem{PhysRevA.77.010101}
Y. Kayanuma and K. Saito,
Coherent destruction of tunneling, dynamic localization, and the Landau--Zener formula,
Phys. Rev. A \textbf{77}, 010101(R) (2008).

\bibitem{IVAKHNENKO20231}
O.~V. Ivakhnenko, S.~N. Shevchenko, and F. Nori,
Nonadiabatic Landau--Zener--St\"{u}ckelberg--Majorana transitions, dynamics, and interference,
Phys. Rep. \textbf{995}, 1--89 (2023).



\bibitem{Kohler24} 
S. Kohler, Quantum dissipation at conical intersections of quasienergies. 
{\emph{Phys. Rev. A}} \textbf{110}, 052218 (2024).

\bibitem{ChargePrior} 
S. Kohler and D. Gu\'ery-Odelin, Topological charges and parity selection at Floquet quasienergy degeneracies. {arXiv:2609.00975} (2026).


\bibitem{FengJets}
Feng, L., Hu, J., Clark, L. W. \& Chin, C. Correlations in high-harmonic generation of matter-wave jets revealed by pattern recognition. {\textit{Science}} \textbf{363}, 521--524 (2019).

\bibitem{HuUnruh}
Hu, J., Feng, L., Zhang, Z. \& Chin, C. Quantum simulation of Unruh radiation. {\textit{Nat. Phys.}} \textbf{15}, 785--789 (2019).

\bibitem{ZhangPatterns}
Zhang, Z., Yao, K.-X., Feng, L., Hu, J. \& Chin, C. Pattern formation in a driven Bose--Einstein condensate. {\textit{Nat. Phys.}} \textbf{16}, 652--656 (2020).


\bibitem{Inouye1998}
Inouye, S., Andrews, M. R., Stenger, J., Miesner, H.-J., Stamper-Kurn, D. M. \& Ketterle, W. Observation of Feshbach resonances in a Bose--Einstein condensate.
\textit{Nature} \textbf{392}, 151--154 (1998).

\bibitem{Donley2002}
Donley, E. A., Claussen, N. R., Thompson, S. T. \& Wieman, C. E.
Atom--molecule coherence in a Bose--Einstein condensate. \textit{Nature}
\textbf{417}, 529--533 (2002).

\bibitem{Chin2010}
Chin, C., Grimm, R., Julienne, P. \& Tiesinga, E. Feshbach resonances in ultracold gases. \textit{Rev. Mod. Phys.} \textbf{82}, 1225--1286 (2010).

\bibitem{Winkler2005}
Winkler, K., Thalhammer, G., Theis, M., Ritsch, H., Grimm, R., \& Denschlag, J. Hecker. Atom-molecule dark states in a Bose-Einstein condensate. \textit{Phys. Rev. Lett.} \textbf{95}, 063202 (2005).

\bibitem{Wu2012}
Wu, Haibin, \& Thomas, J. E. Optical control of Feshbach resonances in Fermi gases using molecular dark states. \textit{Phys. Rev. Lett.} \textbf{108}, 010401 (2012).

\bibitem{Jagannathan2016}
Jagannathan, A. and Arunkumar, N. and Joseph, J. A. and Thomas, J. E. Optical Control of Magnetic Feshbach Resonances by Closed-Channel Electromagnetically Induced Transparency. \textit{Phys. Rev. Lett.} \textbf{116}, 075301 (2016).




\bibitem{WangMWIT}
Wang, T., Liu, Y., Chen, W., Zhang, Z. \& Hu, J. Matter-wave induced transparency. {arXiv:2607.03820} (2026).

\bibitem{Guthmann2026}
Guthmann, A., Kienesberger, L.M., Lang, F. \textit{et al.} Engineering a Bound State in the Continuum via Quantum Interference.
\textit{arXiv:2602.07809} (2026).

\bibitem{Wang2025}
Wang, T. \textit{et al.} Observation of modulation-induced Feshbach resonance.
\textit{Phys. Rev. Lett.} \textbf{135}, 203201 (2025).

\bibitem{Guthmann2025}
Guthmann, A., Lang, F., Kienesberger, L. M., Barbosa, S. \& Widera, A. Floquet engineering of Feshbach resonances in ultracold gases. \textit{Sci. Adv.}
\textbf{11}, eadw3856 (2025).


\bibitem{Shirley1965}
Shirley, J. H. Solution of the Schr\"odinger equation with a Hamiltonian periodic in time. \textit{Phys. Rev.} \textbf{138}, B979--B987 (1965).

\bibitem{Sambe1973}
Sambe, H. Steady states and quasienergies of a quantum-mechanical system in an oscillating field. \textit{Phys. Rev. A} \textbf{7}, 2203--2213 (1973).

\bibitem{PhysRevResearch.5.023204}
Li, Jiaming and Wang, Tishuo and Luo, Le and Vemuri, Sreya and Joglekar, Yogesh N. Unification of quantum Zeno--anti Zeno effects and parity-time symmetry breaking transitions. \textit{Phys. Rev. Res.}
\textbf{5}, 023204 (2023).



\bibitem{Newberger1982}
Newberger, B. S. New sum rule for products of Bessel functions with application
to plasma physics. \textit{J. Math. Phys.} \textbf{23}, 1278--1281 (1982).

\bibitem{Newberger1983}
Newberger, B. S. Erratum: New sum rule for products of Bessel functions with
application to plasma physics. \textit{J. Math. Phys.} \textbf{24}, 2250
(1983).

\bibitem{BakkerTemme1984}
Bakker, M. \& Temme, N. M. Sum rule for products of Bessel functions: comments
on a paper by Newberger. \textit{J. Math. Phys.} \textbf{25}, 1266--1267
(1984).

\bibitem{PhysRevA.109.033702}
J.~G. Russo and M.~Tierz,
Landau-Zener transition rates of superconducting qubits and the absorption spectrum in quantum dots,
\emph{Phys. Rev. A} \textbf{109}, 033702 (2024).

\bibitem{PhysRevB.93.075405}
Fulga, I. C. and Maksymenko, M.
Scattering matrix invariants of Floquet topological insulators,
\emph{Phys. Rev. B} \textbf{93}, 075405 (2016).

\bibitem{Falconer2014}
Falconer, K. \textit{Fractal Geometry: Mathematical Foundations and
Applications} 3rd edn (Wiley, 2014).

\bibitem{Olver2010}
Olver, F. W. J. \textit{et al.} \textit{NIST Handbook of Mathematical
Functions} (Cambridge Univ. Press, 2010).

\bibitem{Sher2023}
Sher, D. A. Joint asymptotic expansions for Bessel functions.
\textit{Pure Appl. Anal.} \textbf{5}, 461--505 (2023).

\bibitem{Filonov2024}
Filonov, N., Levitin, M., Polterovich, I. \& Sher, D. A.
Uniform enclosures for the phase and zeros of Bessel functions and their derivatives.
\textit{SIAM J. Math. Anal.} \textbf{56}, 7644--7682 (2024).



\bibitem{Chen2022}
Chen, H., Fraser, J. M. \& Yu, H. Dimensions of the popcorn graph.
\textit{Proc. Am. Math. Soc.} \textbf{150}, 4729--4742 (2022).

\bibitem{PhysRevA.87.032517}
Berninger, Martin and Zenesini, Alessandro and Huang, Bo and Harm, Walter and N{\"a}gerl, Hanns-Christoph and Ferlaino, Francesca and Grimm, Rudolf and Julienne, Paul S. and Hutson, Jeremy M. Feshbach resonances, weakly bound molecular states, and coupled-channel potentials for cesium at high magnetic fields. 
\emph{PhysRevA.} \textbf{87}, 032517 (2013).

\bibitem{Bauer2009}
Bauer, D., Lettner, M., Vo, C. et al. Control of a magnetic Feshbach resonance with laser light. 
\emph{Nature Phys} \textbf{5}, 339–342 (2009).






\bibitem{477342}
J.~F. Hoburg, ``Principles of quasistatic magnetic shielding with cylindrical and spherical shields,'' \emph{IEEE Transactions on Electromagnetic Compatibility}, vol.~37, no.~4, pp.~574--579, (1995).

\bibitem{Podobedov2009}
B.~Podobedov, L.~Ecker, D.~A.~Harder, and G.~Rakowsky, ``Eddy current shielding by electrically thick vacuum chambers,'' in \emph{Proc. 23rd Particle Accelerator Conf. (PAC'09)}, Vancouver, Canada, May 2009, paper TH5PFP083, pp.~3398--3400.


\bibitem{Kendrick2015}
B. K. Kendrick, Jisha Hazra, and N. Balakrishnan, The geometric phase controls ultracold chemistry,
\emph{Nature Communications}, vol. 6, no. 1, p. 7918, 2015,
doi: 10.1038/ncomms8918.

\bibitem{Valahu2023}
Valahu, C.H., Olaya-Agudelo, V.C., MacDonell, R.J. et al.
Direct observation of geometric-phase interference in dynamics around a conical intersection,
\emph{Nat. Chem.} \textbf{15}, 1503–1508 (2023).

\bibitem{Li2019}
Li, J., Harter, A.K., Liu, J. et al.
Observation of parity-time symmetry breaking transitions in a dissipative Floquet system of ultracold atoms,
\emph{Nat Commun} \textbf{10}, 855 (2019).

\bibitem{PhysRevLett.110.016603}
Gustavsson, Simon and Bylander, Jonas and Oliver, William D.
Time-Reversal Symmetry and Universal Conductance Fluctuations in a Driven Two-Level System,
\emph{Phys. Rev. Lett.} \textbf{110}, 016603 (2013).

\bibitem{PhysRevB.92.245422}
Forster, Florian and M{\"u}hlbacher, Max and Blattmann, Ralf and Schuh, Dieter and Wegscheider, Werner and Ludwig, Stefan and Kohler, Sigmund.
Landau-Zener interference at bichromatic driving,
\emph{Phys. Rev. B} \textbf{92}, 245422 (2015).

\end{thebibliography}
\end{document}